\documentclass[preprint,12pt]{elsarticle}

\usepackage[utf8]{inputenc}
\usepackage{amsmath,amssymb}
\usepackage[most]{tcolorbox}
\usepackage{graphicx}
\usepackage{float}
\usepackage{placeins}
\usepackage{flafter}
\usepackage{subcaption}
\usepackage{lscape}
\usepackage{multicol}
\usepackage{array}
\usepackage{url}
\usepackage{hyperref}
\hypersetup{
  hidelinks
}
\journal{Energy and Buildings}

\makeatletter
\def\@makefntext#1{%
  \noindent\makebox[0pt][r]{\@thefnmark.\ }#1}
\makeatother

\begin{document}

\begin{frontmatter}

\title{Capacity-Aware Residential Incentive-Based Demand Response through Appliance-Level Load Coordination}

\author[inst1]{Shafagh Abband Pashaki}
\ead{spashaki@lincoln.ac.uk}

\author[inst1]{Sepehr Maleki}
\ead{smaleki@lincoln.ac.uk}

\author[inst1]{Amir Badiee}
\ead{abadiee@lincoln.ac.uk}

\affiliation[inst1]{
  organization={Lincoln AI Lab, University of Lincoln},
  city={Lincoln},
  country={United Kingdom}
}

\begin{abstract}

\noindent This paper proposes a Capacity-Aware Demand Response (CADR) framework for
residential incentive-based demand response, designed to coordinate household
flexibility relative to an operational capacity target. The service provider
selects household-specific hourly incentives using a Double Deep Q-Network,
while appliance-level home energy management systems provide power
curtailment and load shifting. The state representation retains relevant
information from earlier scheduling decisions to represent intertemporal
scheduling effects in subsequent incentive decisions. The framework is
evaluated using real residential electricity consumption and wholesale price
data over full-month test periods and multiple independent runs. CADR reduces
capacity-exceedance hours by 43.50--56.12\% and cumulative excess energy by
74.48--78.99\%, while reducing mean daily peak demand by approximately
25--26\% and the peak-to-average ratio by about 17\%. Shifted demand is fully
restored without producing secondary capacity violations in the evaluated
cases. Compared with a capacity-blind elasticity-based demand response
benchmark, CADR achieves lower cumulative excess, a substantially lower
peak-to-average ratio, and less than half the net curtailed energy, while the
benchmark leaves fewer residual exceedance hours. Overall, the results show
the potential of household-specific incentives and appliance-level load
coordination for capacity-aware residential demand management.

\end{abstract}

\begin{keyword}
Incentive-Based Demand Response \sep
Capacity-Aware Demand Response \sep
Deep Reinforcement Learning \sep
Home Energy Management System \sep
Residential Demand Flexibility
\end{keyword}

\end{frontmatter}

\section{Introduction}
\label{sec:introduction}

\noindent Residential incentive-based demand response (IBDR) provides a
mechanism for service providers (SPs) to obtain short-term demand flexibility
by rewarding participating end users (EUs) for modifying household electricity
consumption.
Effective residential IBDR must account not only for immediate demand
reduction but also for how current incentive decisions affect demand in later
hours \cite{deng2026temporal}. Household flexibility includes both power curtailment and load shifting
across hours \cite{li2025yearround}, and deferred demand must be served later. A decision that
reduces demand in one hour may therefore shift part of the demand to a later
hour, affect user dissatisfaction and future incentive payments, or create a
rebound or secondary peak when deferred loads return. These effects are
particularly important when aggregate demand is managed relative to an
operational capacity target.

\medskip
\noindent IBDR has traditionally been studied using model-based approaches.
Coupon-based mechanisms have been proposed to encourage demand adjustment
\cite{fang2015coupon,li2016dynamic}, while game-theoretic formulations have
been used to represent interactions between electricity providers and
consumers \cite{yu2016supply,yu2017incentive}. Other studies have considered
market-based and optimisation formulations
\cite{erdinc2018novel,yu2018incentive,shahryari2018improved,
ghazvini2015incentive,ghazvini2015multi,vuelvas2018limiting}, as well as
elasticity and nonlinear consumer-response models
\cite{asadinejad2018evaluation,rahmani2016modeling,
rahmani2016nonlinear,hussain2024social}. These approaches often rely on explicit models and
parameters describing participant or system behaviour, motivating increasing
use of reinforcement learning (RL) for adaptive demand-response decision
making \cite{vazquez2019reinforcement}. RL has also been applied to
residential appliance scheduling and flexible-load coordination
\cite{alfaverh2020demand,lu2019demand,xu2020multi,
chung2020distributed,zhang2019cooperative,ren2024data, wu2024smart, yao2025hierarchical}.

\medskip
\noindent More directly related to IBDR, Lu and Hong~\cite{lu2019incentive}
use a single-agent RL approach to compute incentive rates for heterogeneous
customers while considering participant and service-provider objectives.
Wen et al.~\cite{wen2020modified} extend this direction by incorporating photovoltaic (PV)
generation into the incentive-setting formulation, while Xu et
al.~\cite{xu2020modified} further incorporate historical incentive
information into the RL-based decision process. These studies establish
RL-based incentive design that considers both service-provider and
participant objectives. Building on this line of work, the present study
couples household-specific incentive setting with appliance-level flexibility
and explicit capacity-target tracking.

\medskip
\noindent Van Tilburg et al.~\cite{van2023marl} develop the multi-agent
reinforcement learning for incentive-based residential demand response
(MARL-iDR) framework, in which an aggregator agent and residential participant
agents are trained jointly. Appliance flexibility is
represented through power-curtailable and time-shiftable loads, with a
disjunctively constrained knapsack problem used for dissatisfaction-aware
appliance scheduling. The aggregator selects a common incentive rate at each
decision step, while participant agents determine their household responses.
The study is evaluated using 25 households and reports a rebound peak
following the rescheduling of deferred loads. It also identifies accumulated
load reduction as information that should be considered in future extensions.
This finding illustrates how a scheduling decision made in one hour can
influence demand again when shifted loads return in later hours.

\medskip
\noindent More recent studies extend residential IBDR towards
distribution-network operation. Ahmed et al.~\cite{ahmed2024effective}
combine aggregator and household agents with appliance-level home energy management system (HEMS) scheduling,
dissatisfaction modelling, rebound mitigation, and feeder-level voltage
support. Their subsequent work~\cite{ahmed2026multi} further incorporates
household PV generation and coordinates demand response with reactive-power
control for voltage regulation. These studies overlap with the present work
in residential IBDR and appliance-level demand response, but differ in both
architecture and primary control objective. The Ahmed frameworks use
multi-agent coordination between aggregator and household agents and focus on
feeder-level voltage support and, subsequently, PV operation. CADR instead
uses the SP as the incentive-setting agent, independently selects an incentive
level for each household, and coordinates appliance-level flexibility
relative to an aggregate operational capacity target. The present study
focuses on aggregate capacity-aware demand management rather than feeder-level
power-flow or voltage control.

\medskip
\noindent Overall, previous studies have established RL-based incentive
design, heterogeneous household response, appliance-level scheduling,
multi-agent coordination, rebound mitigation, and network-oriented extensions
of IBDR. A remaining challenge relevant to the present study is the
coordination of household-specific incentive setting with heterogeneous
appliance-level flexibility when aggregate demand is managed relative to an
operational capacity target. In this setting, curtailment and time shifting
must be coordinated so that demand is reduced when needed while deferred
loads and their associated incentive information remain consistently
represented across decision hours. To address this challenge, this paper
proposes a Capacity-Aware Demand Response (CADR) framework in which the SP
independently selects an hourly incentive level for each household while
residential HEMSs provide appliance-level responses. The incentive-setting
problem is formulated as a finite-horizon Markov decision process (MDP) whose
state combines current demand and available flexibility with previously
scheduled loads, reductions, and incentive-payment information. For shifted
demand, the incentive rate assigned at the original scheduling decision is
retained until the deferred response occurs. The reward combines SP and EU
economic terms with capacity-target tracking and a no-need penalty that
discourages positive incentives when aggregate demand is already below the
capacity target.

\medskip
\noindent A standard Double Deep Q-Network (DDQN) is used to learn the
discrete incentive policy, with one-step-ahead wholesale-price and
household-load forecasts generated by long short-term memory (LSTM) models included in the SP
observations. DDQN is suited to the finite discrete incentive action space and
reduces Q-value overestimation by separating action selection from action
evaluation. The methodological focus is the capacity-aware formulation of the
incentive-setting problem and its coordination with heterogeneous
appliance-level flexibility. For comparative evaluation, CADR is also
assessed against an elasticity-based demand response (EBDR) benchmark derived
from prior IBDR formulations and implemented without the operational capacity
target in its decision-making.

\medskip
\noindent The main contributions of this work are as follows:
\begin{itemize}

\item A capacity-aware residential IBDR formulation is developed in which
the SP independently selects household-specific incentive levels while the
reward combines SP and EU economic terms with capacity-target tracking and a
no-need penalty that discourages positive incentives when demand reduction is
not required.

\item Household-specific incentives are coordinated with heterogeneous
appliance-level HEMS responses representing power-controllable, interruptible
time-shiftable, and non-interruptible time-shiftable loads. The state
additionally retains previously scheduled loads, reductions, and associated
incentive-payment information so that the intertemporal consequences of load
shifting remain represented across decision hours.

\item The framework is evaluated in a three-household residential case study
over the complete July and August 2018 test periods using three independently
trained runs, together with an additional low-demand robustness check. The
evaluation separates net curtailment from energy-conserving load shifting and
examines capacity exceedances, rebound and secondary-peak behaviour, and SP
and EU economic outcomes. CADR is additionally compared with a
literature-based, capacity-blind EBDR benchmark to examine differences in
curtailment intensity, aggregate load shaping, and response relative to the
operational capacity target. Reward-parameter sensitivity analyses are also
used to support the selected CADR configuration.

\end{itemize}

\section{Demand response model}
\label{sec:demand_response_model}

\begin{figure}[!htbp]
    \centering
    \includegraphics[width=\textwidth]{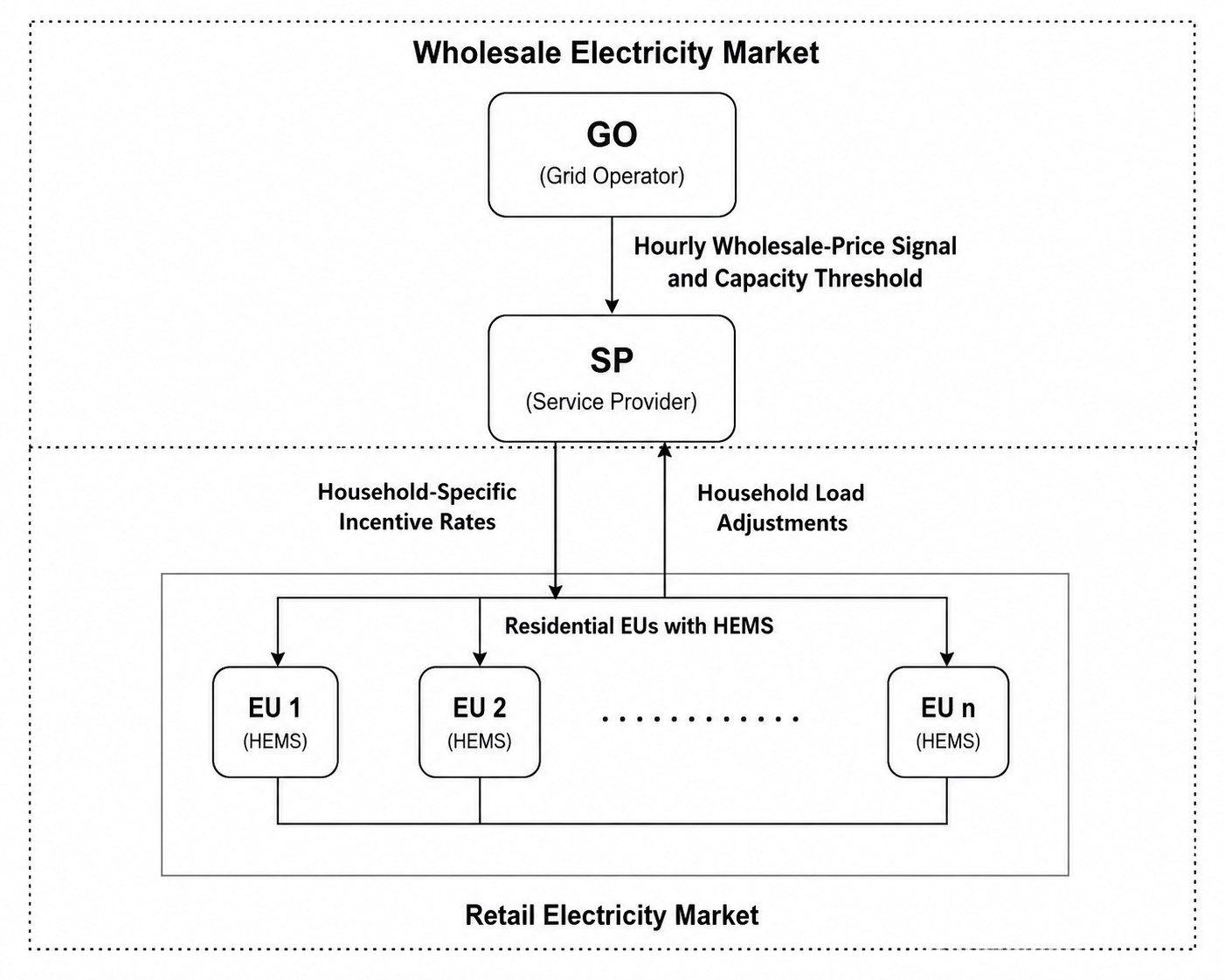}
    \caption{Hierarchical electricity market structure of the proposed IBDR scheme.}
    \label{fig:hierarchical_market_model}
\end{figure}

\noindent This section describes the system model and the interactions among the grid operator (GO), SP, and residential EUs, as illustrated in Fig.~\ref{fig:hierarchical_market_model}. The GO interacts with the wholesale market and provides the hourly wholesale-price signal together with a capacity threshold for the aggregated residential load. The SP purchases electricity at the wholesale price and coordinates the demand response (DR) of participating EUs at the retail level by communicating household-specific hourly incentive rates. The resulting appliance-level load adjustments are aggregated at the SP level. The proposed capacity-aware framework uses the capacity threshold to reduce aggregate-load exceedances rather than enforce it as a hard limit. EU discomfort is represented through appliance-specific dissatisfaction costs.

\subsection{Service provider model}

\noindent The SP aggregates residential demand and determines
household-specific hourly incentive rates in the proposed IBDR framework.
At each hour $h$, the SP considers the aggregate residential load, the
capacity threshold, and the wholesale electricity price. Its net economic
value over the scheduling horizon depends on the value of the achieved load
reductions and the corresponding incentive payments.
\medskip

\noindent The hourly energy reduction of EU $n$ relative to its baseline
consumption is defined as

\begin{equation}
\Delta E_{n,h}
=
\max
\left(
0,\,
E^{\mathrm{base}}_{n,h}
-
E^{\mathrm{post}}_{n,h}
\right),
\label{eq:baseline_reduction}
\end{equation}

\noindent where $E^{\mathrm{base}}_{n,h}$ is the baseline energy consumption
of EU $n$ during hour $h$, and $E^{\mathrm{post}}_{n,h}$ is its energy
consumption after the demand-response action.

\medskip

\noindent The incentive payment associated with the response of
EU $n$ at hour $h$ is denoted by $P_{n,h}$. For a response determined by
the current-hour incentive, the payment is calculated using
$\lambda_{n,h}$, the incentive rate offered to EU $n$ at hour $h$, and
the corresponding load reduction. When the response is associated with an earlier rescheduling decision, the incentive rate assigned at the time of scheduling is retained and applied to the corresponding load reduction. Thus, $P_{n,h}$ represents the incentive payment associated with the response at hour $h$.
\medskip

\noindent The net economic value of the SP over the scheduling horizon is
expressed as

\begin{equation}
V^{\mathrm{SP}}
=
\sum_{h=1}^{H}
\sum_{n=1}^{N}
\left[
p_h\Delta E_{n,h}
-
P_{n,h}
\right],
\label{eq:SP_value}
\end{equation}

\noindent where $N$ is the number of participating EUs, $H$ is the number
of hourly intervals, and $p_h$ is the realised wholesale electricity price at hour $h$. The term
$p_h\Delta E_{n,h}$ represents the price-based value of the load
reduction, whereas $P_{n,h}$ represents the corresponding
incentive payment~\cite{lu2019incentive,wen2020modified}. Both terms are
therefore based on the household response, although the applicable
incentive rate may have been assigned at the current decision hour or
retained from an earlier rescheduling decision.

\subsection{End-user model}

\noindent This subsection describes the response of residential EUs to the incentive rates communicated by the SP. It first presents the EU utility and appliance classification, followed by the response mechanisms for power-controllable and time-shiftable appliances.

\subsubsection{EU utility and appliance classification}

\noindent Each participating residential EU is equipped with a HEMS that responds to the household-specific incentive rates offered by the SP. The HEMS selects feasible curtailment and rescheduling actions for flexible appliances. The EU receives an incentive payment for its load reduction, while changes from the preferred appliance operation introduce dissatisfaction. The utility of EU $n$ over the scheduling horizon is defined as

\begin{equation}
U_n
=
\sum_{h=1}^{H}
\left[
\rho\,P_{n,h}
-
(1-\rho)\,C^{\mathrm{dis}}_{n,h}
\right],
\label{eq:EU_utility}
\end{equation}

\noindent where $P_{n,h}$ is the incentive payment received by EU $n$ at
hour $h$, $C^{\mathrm{dis}}_{n,h}$ is the corresponding dissatisfaction
cost, and $\rho\in[0,1]$ controls the relative contribution of the two terms.
The representation of EU response through incentive benefit and
dissatisfaction is consistent with prior residential demand-response
formulations~\cite{lu2019demand,van2023marl}. The dissatisfaction
coefficients are parameterised so that the resulting dissatisfaction
quantities are expressed in cent-equivalent units, consistent with the
incentive-payment and EU-utility reporting convention.

\medskip

\noindent The appliance set of household $n$, denoted by $\mathcal{D}_n$, is partitioned into three mutually exclusive subsets

\begin{equation}
\mathcal{D}_n
=
\mathcal{D}_n^{\mathrm{PC}}
\cup
\mathcal{D}_n^{\mathrm{TS}}
\cup
\mathcal{D}_n^{\mathrm{NS}},
\label{eq:appliance_sets}
\end{equation}

\noindent where $\mathcal{D}_n^{\mathrm{PC}}$ contains power-controllable (PC) appliances, $\mathcal{D}_n^{\mathrm{TS}}$ contains time-shiftable (TS) appliances, and $\mathcal{D}_n^{\mathrm{NS}}$ contains non-shiftable (NS) appliances that are not controlled by the IBDR programme. In this study, the air conditioner (AC) is modelled as a PC appliance. The TS appliances are further divided into interruptible (TS-I) and non-interruptible (TS-NI) subsets

\begin{equation}
\mathcal{D}_n^{\mathrm{TS}}
=
\mathcal{D}_n^{\mathrm{TS,I}}
\cup
\mathcal{D}_n^{\mathrm{TS,NI}},
\label{eq:TS_appliance_sets}
\end{equation}

\noindent where electric vehicle (EV) charging belongs to $\mathcal{D}_n^{\mathrm{TS,I}}$, while the washing machine (WM), dishwasher (DW), and dryer belong to $\mathcal{D}_n^{\mathrm{TS,NI}}$.

\medskip

\noindent Each controllable appliance $a\in\mathcal{D}_n^{\mathrm{PC}}\cup\mathcal{D}_n^{\mathrm{TS}}$ is assigned a fixed dissatisfaction coefficient $\beta_{n,a}>0$. This household- and appliance-specific parameter represents the sensitivity of the resident to power curtailment or time shifting.

\medskip

\noindent The household energy consumption after the demand-response action is expressed as

\begin{equation}
E^{\mathrm{post}}_{n,h}
=
E^{\mathrm{base}}_{n,h}
-
E^{\mathrm{curt}}_{n,h}
-
E^{\mathrm{out}}_{n,h}
+
E^{\mathrm{in}}_{n,h},
\label{eq:household_load_balance}
\end{equation}

\noindent where $E^{\mathrm{curt}}_{n,h}$ is the energy curtailed at hour $h$, $E^{\mathrm{out}}_{n,h}$ is the energy shifted from hour $h$, and $E^{\mathrm{in}}_{n,h}$ is the energy shifted into hour $h$. Rescheduled energy is conserved over the scheduling horizon, while demand that cannot be shifted feasibly remains at its original time. The household-level energy reduction $\Delta E_{n,h}$ is calculated using Eq.~\eqref{eq:baseline_reduction}.

\subsubsection{Power-controllable appliance response}

\noindent For each power-controllable appliance
$a\in\mathcal{D}_n^{\mathrm{PC}}$, the HEMS selects a curtailment rate from
the finite set of feasible rates $\mathcal{R}$. Let $r\in\mathcal{R}$ denote
a candidate curtailment rate, and let $E_{n,a,h}$ denote the baseline energy
consumption of appliance $a$ in household $n$ during hour $h$. The resulting
appliance-level energy reduction is

\begin{equation}
\Delta E^{\mathrm{PC}}_{n,a,h}(r)
=
rE_{n,a,h}.
\label{eq:PC_deltaE}
\end{equation}

\medskip

\noindent The corresponding dissatisfaction cost is represented using a
quadratic function of the curtailed fraction, consistent with prior
incentive-based demand-response formulations
~\cite{fahrioglu2002using,van2023marl},

\begin{equation}
C^{\mathrm{PC}}_{n,a,h}(r)
=
\beta_{n,a}
\left(
\frac{
\Delta E^{\mathrm{PC}}_{n,a,h}(r)
}{
E_{n,a,h}
}
\right)^2
=
\beta_{n,a}r^2.
\label{eq:PC_cost}
\end{equation}

\medskip

\noindent The energy reduction therefore depends on both the curtailment rate and the baseline appliance consumption, while dissatisfaction depends on the relative curtailment rate. For the incentive rate $\lambda_{n,h}$, the HEMS selects the curtailment response according to

\begin{equation}
r^{\star}_{n,a,h}
\in
\arg\max_{r\in\mathcal{R}}
\left[
\lambda_{n,h}
\Delta E^{\mathrm{PC}}_{n,a,h}(r)
-
C^{\mathrm{PC}}_{n,a,h}(r)
\right].
\label{eq:PC_best_response}
\end{equation}

\noindent Hereafter, $\Delta E^{\mathrm{PC}}_{n,a,h}$ and $C^{\mathrm{PC}}_{n,a,h}$ denote their values at the selected curtailment rate $r^{\star}_{n,a,h}$. Equation~\eqref{eq:PC_best_response} compares the incentive payment and dissatisfaction for each feasible curtailment rate. The preference weight $\rho$ is applied only when forming the aggregate EU utility in Eq.~\eqref{eq:EU_utility}.

\subsubsection{Time-shiftable appliance scheduling}

\noindent Non-interruptible time-shiftable appliances must operate as continuous blocks once started. For each appliance $a\in\mathcal{D}_n^{\mathrm{TS,NI}}$, the HEMS evaluates alternative starting times that satisfy the appliance completion deadline. The load over the complete operating block is considered, and candidate schedules that would create a new capacity-threshold exceedance are excluded.

\medskip

\noindent Let $t^{\mathrm{req}}_{n,a}$ and $t^{\mathrm{new}}_{n,a}$ denote
the requested and selected starting times of appliance $a$, respectively.
The dissatisfaction caused by rescheduling a non-interruptible appliance is
represented using a quadratic delay-based formulation
~\cite{van2023marl} and is defined as

\begin{equation}
C^{\mathrm{TS,NI}}_{n,a,h}
=
\beta_{n,a}
\left(
t^{\mathrm{new}}_{n,a}
-
t^{\mathrm{req}}_{n,a}
\right)^2,
\qquad
h=t^{\mathrm{req}}_{n,a}.
\label{eq:TSNI_cost}
\end{equation}

\noindent The dissatisfaction of the complete operating block is recorded once at its original request hour. If no feasible alternative starting time is available, the appliance remains at its original schedule. This screening applies only to rescheduling destinations; it does not
eliminate pre-existing exceedances or impose the 7-kW target as a hard
system-wide constraint.

\medskip

\noindent Interruptible time-shiftable appliances, represented in this study by EV charging, can be partially rescheduled within their feasible charging windows. The HEMS shifts feasible portions of the charging request to later hours by considering the remaining charging window, the aggregate residential load, and the available capacity margin. Energy that cannot be shifted feasibly remains at its original hour.

\medskip

\noindent For EV charging, dissatisfaction depends on both the delay and the fraction of the original request that is shifted. The dissatisfaction associated with an EV request at hour $h$ is defined as

\begin{equation}
C^{\mathrm{TS,I}}_{n,a,h}
=
\beta_{n,a}
\sum_{t=h+1}^{d_{n,a}}
\frac{
E^{\mathrm{shift}}_{n,a,h\rightarrow t}
}{
E^{\mathrm{avail}}_{n,a,h}
}
(t-h)^2,
\label{eq:TSI_cost}
\end{equation}

\noindent where $d_{n,a}$ is the charging-window deadline, $E^{\mathrm{shift}}_{n,a,h\rightarrow t}$ is the energy shifted from hour $h$ to hour $t$, and $E^{\mathrm{avail}}_{n,a,h}$ is the EV energy available for shifting at hour $h$. Longer delays and larger shifted fractions therefore produce higher dissatisfaction. Energy that remains at its original hour does not incur shifting-delay dissatisfaction.

\medskip

\noindent The total dissatisfaction of EU $n$ at hour $h$ is expressed as

\begin{equation}
C^{\mathrm{dis}}_{n,h}
=
\sum_{a\in\mathcal{D}_n^{\mathrm{PC}}}
C^{\mathrm{PC}}_{n,a,h}
+
\sum_{a\in\mathcal{D}_n^{\mathrm{TS,I}}}
C^{\mathrm{TS,I}}_{n,a,h}
+
\sum_{a\in\mathcal{D}_n^{\mathrm{TS,NI}}}
C^{\mathrm{TS,NI}}_{n,a,h}.
\label{eq:EU_Cdis}
\end{equation}

\noindent Power-controllable appliance dissatisfaction is recorded at the hour of curtailment. EV and non-interruptible appliance dissatisfaction are recorded once at the original request hour.

\medskip

\noindent The economic quantities defined above, together with the capacity
threshold, provide the basis for the reward formulation presented in
Section~\ref{sec:mdp_formulation}.

\section{Incentive optimisation}
\label{sec:incentive_optimisation}

\begin{figure}[!htbp]
    \centering
    \includegraphics[width=\textwidth]{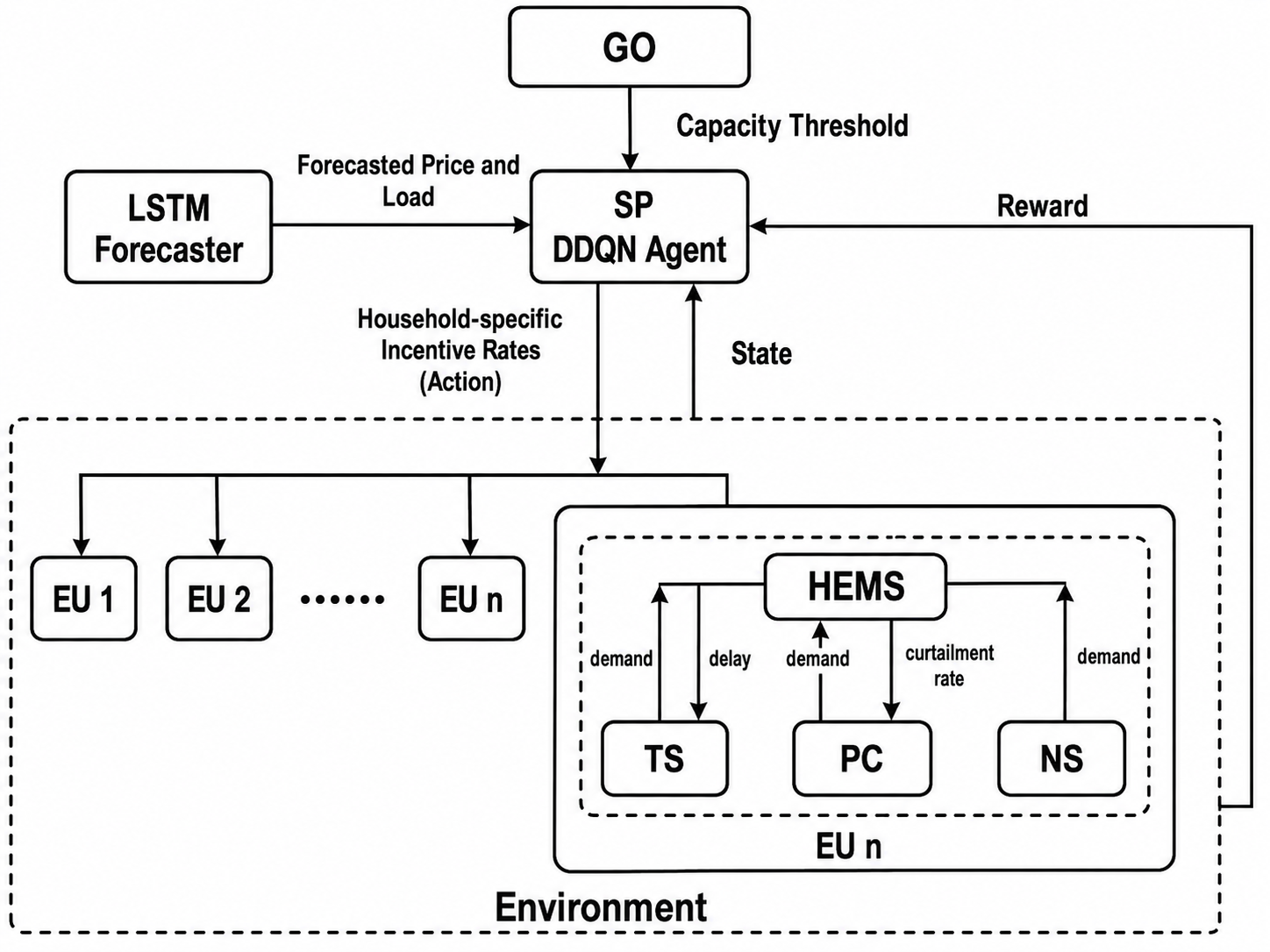}
    \caption{Overall framework of the proposed capacity-aware IBDR scheme.}
    \label{fig:overall_capacity_aware_ibdr_framework}
\end{figure}

\noindent In the proposed capacity-aware framework, the SP acts as the decision-making agent, while the participating EUs and their appliance-level responses constitute the environment. At each decision hour, the SP uses one-step-ahead wholesale-price and residential-load forecasts generated by the LSTM models~\cite{memarzadeh2021short}, together with current system observations and capacity-threshold information, to determine household-specific incentive rates. This sequential decision problem is formulated as a finite-horizon MDP, for which the incentive policy is learned using DDQN. The state, action, and reward of the MDP are defined below, followed by the DDQN learning procedure. The overall framework is illustrated in Fig.~\ref{fig:overall_capacity_aware_ibdr_framework}.

\subsection{MDP formulation}
\label{sec:mdp_formulation}

\noindent At hour $h$, the SP observes the state $s_h$, selects a joint incentive action $a_h$, and receives an hourly reward $R_h$ after the EUs respond through their HEMSs. The environment then updates the household-load and scheduling information to form the next state $s_{h+1}$. These one-step-ahead forecasts form part of the state information available
to the SP.

\medskip

\noindent\textbf{State representation.}
The state describes the forecasted residential demand, the available appliance flexibility, and the effects of earlier scheduling decisions. Let $L^{\mathrm{pre}}_{n,h}$ denote the load of household $n$ immediately before the current action. It includes the one-step-ahead forecasted demand originally scheduled for hour $h$ together with any demand shifted into that hour by earlier decisions. The aggregate pre-action load and the required load reduction are respectively defined as
$L^{\mathrm{pre}}_h=\sum_{n=1}^{N}L^{\mathrm{pre}}_{n,h}$
and
$d_h=\max(0,L^{\mathrm{pre}}_h-L^{\mathrm{cap}})$,
where $L^{\mathrm{cap}}$ is the aggregate capacity threshold. Table~\ref{tab:state_representation} summarises the state components. 

\begin{table}[!t]
\centering
\footnotesize
\caption{State components used in the MDP formulation.}
\label{tab:state_representation}
\setlength{\tabcolsep}{3pt}
\begin{tabular}{
>{\raggedright\arraybackslash}p{0.25\columnwidth}
>{\raggedright\arraybackslash}p{0.51\columnwidth}
>{\centering\arraybackslash}p{0.12\columnwidth}}
\hline
State component
&
Information included
&
Dimension
\\
\hline
Household demand and flexibility
&
Pre-action household load and the PC, EV, and TS-NI demand currently available for adjustment
&
$4N$
\\
Previously scheduled quantities
&
Loads, reductions, and incentive payments fixed by earlier scheduling decisions
&
$8N$
\\
Price and time information
&
Forecasted wholesale-price input, hour of day, holiday indicator, and weekend indicator
&
$4$
\\
Aggregate load information
&
Aggregate pre-action load, indication of whether reduction is required, and the required reduction
&
$3$
\\
\hline
\end{tabular}
\end{table}

\medskip
\noindent The eight commitment-related quantities retained for each household
are the shifted-in load already committed for the next hour and for the
remaining horizon; current, next-hour, and remaining pending origin-reduction
commitments; and the corresponding current, next-hour, and remaining locked
incentive-payment commitments. Together with the four current
demand/flexibility quantities, these give 12 household-specific variables and
a total state dimension of $12N+7$. All
future-hour quantities are consequences of earlier scheduling decisions and
do not contain unknown future observations.

\medskip
\noindent Household-load and aggregate-load variables are expressed in kW, while hourly energy and reduction variables are expressed in kWh. The wholesale-price forecast and incentive rates are expressed in cent/kWh, and incentive payments are expressed in cent. Continuous state inputs are normalised before being supplied to the DDQN, whereas binary indicators remain unchanged.
\medskip

\noindent\textbf{Action and incentive mapping.}
At each decision hour, the SP selects a dimensionless action level
$z_{n,h}\in\mathcal{Z}=\{0,0.25,0.50,0.75,1\}$
for each participating EU $n$. The resulting joint action is defined as
$a_h=(z_{1,h},\ldots,z_{N,h})\in\mathcal{Z}^{N}$.
The hourly incentive bounds are given by
$\lambda_{\min}=0$ and
$\lambda_{\max,h}=\max(0,0.95p_h)$,
and the household-specific incentive rate is determined as
$\lambda_{n,h}=z_{n,h}\lambda_{\max,h}$.
Accordingly, the joint action space contains $5^N$ possible actions for
$N$ participating EUs. The one-step-ahead wholesale-price forecast is included
in the state, whereas $p_h$ in the incentive bound is the current wholesale
price used by the environment at decision hour $h$.

\medskip

\noindent\textbf{Reward formulation.}
The hourly reward combines an economic component with a capacity-tracking penalty and a penalty for offering incentives when load reduction is not required

\begin{equation}
R_h
=
R^{\mathrm{econ}}_h
-
P^{\mathrm{track}}_h
-
P^{\mathrm{NN}}_h.
\label{eq:hourly_reward}
\end{equation}

\medskip

\noindent The economic component is based on the SP and EU economic
quantities introduced in Section~\ref{sec:demand_response_model}, but uses reward-specific normalised
forms. The corresponding definitions and normalisation procedures are
provided in \ref{app:normalisation}.

\begin{equation}
R_h^{\mathrm{econ}}
=
\omega\,
\widetilde{V}^{\mathrm{SP}}_h
+
(1-\omega)\,
\widetilde{U}^{\mathrm{EU}}_h,
\label{eq:economic_reward}
\end{equation}

\noindent where $\omega\in(0,1)$ controls the relative contribution of
the SP and EU terms.

\medskip

\noindent The capacity-aware target is
$L^{\mathrm{tar}}_h=\min(L^{\mathrm{pre}}_h,L^{\mathrm{cap}})$.
When the pre-action load is below the capacity threshold, the target remains
equal to the pre-action load and no additional reduction is required. When
the pre-action load exceeds the threshold, the capacity threshold becomes
the operational target. The corresponding tracking penalty is

\begin{equation}
P^{\mathrm{track}}_h
=
\lambda_{\mathrm{c}}\,
\mathcal{L}_{\delta}
\left(
\frac{
L^{\mathrm{post}}_h
-
L^{\mathrm{tar}}_h
}{
L^{\mathrm{cap}}
}
\right),
\label{eq:tracking_penalty}
\end{equation}

\noindent where $L^{\mathrm{post}}_h$ is the aggregate post-action load,
$\mathcal{L}_{\delta}$ is the Smooth-L1 loss with transition point $\delta$,
and $\lambda_{\mathrm{c}}$ controls the contribution of the tracking term.
This penalty guides the aggregate load towards the operational target without
treating the capacity threshold as a hard constraint.

\medskip

\noindent The no-need penalty discourages positive incentive actions when the
pre-action load is already at or below the capacity threshold

\begin{equation}
P^{\mathrm{NN}}_h
=
\eta_{\mathrm{NN}}\,
\mathbb{I}
\left(
L^{\mathrm{pre}}_h
\leq
L^{\mathrm{cap}}
+
\epsilon_{\mathrm{cap}}
\right)
\frac{1}{N}
\sum_{n=1}^{N}
z_{n,h},
\label{eq:no_need_penalty}
\end{equation}

\noindent where $\mathbb{I}(\cdot)$ is an indicator function,
$\epsilon_{\mathrm{cap}}$ is a small numerical tolerance used in the
capacity comparison, and $\eta_{\mathrm{NN}}>0$ controls the contribution
of the penalty. This term is zero whenever the pre-action load exceeds the
capacity threshold.
\medskip

\noindent All three reward components are expressed on normalised,
dimensionless scales before they are combined. The corresponding
normalisation procedures are detailed in \ref{app:normalisation}.

\subsection{DDQN-based policy learning}

\noindent A DDQN is used to learn the household-specific incentive policy. Unlike a standard deep Q-network (DQN), DDQN separates action selection from action evaluation, thereby reducing the overestimation of action values during learning~\cite{mnih2015human,van2016deep}. The online network, parameterised by $\theta$, estimates the action values and selects the incentive action, while the target network, parameterised by $\theta^{-}$, is used to construct the learning target.

\medskip

\noindent Each interaction generates a transition containing the current state, selected action, hourly reward, next state, and terminal status. The transitions are stored in a replay buffer, from which mini-batches are sampled uniformly at random. For a non-terminal transition, the DDQN target is defined as

\begin{equation}
y_h
=
R_h
+
\gamma
Q
\left(
s_{h+1},
\underset{a'\in\mathcal{A}}{\arg\max}\,
Q(s_{h+1},a';\theta);
\theta^{-}
\right),
\label{eq:DDQN_target}
\end{equation}

\noindent where $\gamma\in[0,1]$ is the discount factor. For a terminal transition, the target is set to $y_h=R_h$. Thus, the online network selects the next action, while the target network evaluates it.

\medskip

\noindent The online-network parameters are updated using the mean Smooth-L1 loss between the target and predicted action values. Gradients are clipped before each optimisation step to improve training stability.

\medskip

\noindent During training, actions are selected using an $\epsilon$-greedy policy, where a random joint action is selected with probability $\epsilon$ and the action with the highest estimated value is selected otherwise. The value of $\epsilon$ is gradually reduced during training. After each online-network update, the target-network parameters are softly updated according to $\theta^{-}\leftarrow\tau\theta+(1-\tau)\theta^{-}$, where $\tau\in(0,1)$ is the soft-update coefficient.

\section{Experimental setup and evaluation protocol}
\label{sec:experimental_design}

\noindent This section presents the experimental configuration used to
train, select, and evaluate the proposed CADR framework together with the
EBDR benchmark used for comparative
evaluation. The case-study data and simulation setup are first described,
followed by the EBDR formulation and the training, validation,
model-selection, and evaluation protocol.

\medskip

\subsection{Data and simulation setup}

\noindent The case study considers one SP coordinating three residential
EUs, represented by households 661, 3039, and 8565 from the Pecan Street
Dataport data set~\cite{dataport}. Hourly appliance-level residential load
data for 2018 are used together with the corresponding hourly Electric Reliability Council of Texas (ERCOT)
wholesale-price data obtained through EnergyOnline~\cite{energyonline}.
The historical load and price series are used to generate the one-step-ahead
LSTM forecasts supplied to the CADR DDQN framework, with forecasting details
provided in \ref{app:lstm_forecasting}.

\medskip

\noindent For CADR, the aggregate operational capacity target is fixed at
$L^{\mathrm{cap}}=7$~kW throughout training, validation, and evaluation.
It serves as the reference for identifying aggregate-load exceedances and
is not enforced as a hard constraint. The 7-kW value is prescribed as the
case-study operating reference and is not derived from a feeder thermal or
voltage limit.

\medskip

\noindent The same three households and underlying demand and price data are
used in both CADR and EBDR. The appliance-level HEMS configuration and the
household- and appliance-specific dissatisfaction coefficients apply to CADR
and are fixed across its independent runs; the corresponding coefficients
are reported in \ref{app:dissatisfaction_coefficients}.

\subsection{EBDR benchmark}
\label{sec:ebdr_benchmark}

\noindent To provide a comparative evaluation, CADR is assessed against the
EBDR benchmark. EBDR is implemented as a capacity-blind, curtailment-only
DDQN controller whose response formulation is based on elasticity-based
incentive-response models used in prior IBDR studies
~\cite{lu2019incentive,wen2020modified,xu2020modified,lu2018dynamic}.
EBDR uses the same three households, underlying demand and wholesale-price
data, and DDQN learning backbone as CADR, but represents household response
through an aggregate elasticity model rather than the appliance-level HEMS
used by CADR.

\medskip

\noindent At each hour $h$, EBDR selects a normalised action level
$a_{n,h}\in\{0,0.25,0.50,0.75,1\}$ for each household $n$.
\noindent The resulting household demand reduction is

\begin{equation}
\Delta E^{\mathrm{EBDR}}_{n,h}
=
\operatorname{clip}
\left(
E^{\mathrm{base}}_{n,h}\,
\xi_h\,
a_{n,h},
\;
0,
\;
0.3E^{\mathrm{base}}_{n,h}
\right),
\label{eq:ebdr_response}
\end{equation}

\noindent where $E^{\mathrm{base}}_{n,h}$ is the household baseline demand
and $\xi_h$ is the hourly demand-elasticity coefficient. Following the
literature-based parameterisation adopted for this benchmark
~\cite{lu2019incentive,wen2020modified,xu2020modified,lu2018dynamic},
$\xi_h$ is set to $0.5$, $0.3$, and $0.1$ during the off-peak, mid-peak,
and on-peak periods, respectively, and the hourly reduction is limited to
30\% of the household baseline demand. Unlike CADR, EBDR models only
aggregate curtailment and does not represent appliance-level load shifting
or deferred demand restoration.

\medskip

\noindent EBDR is capacity-blind by construction. The operational capacity
target $L^{\mathrm{cap}}$ is not included in its state, reward, or action
selection and is not used during training or checkpoint selection.
Capacity-based performance measures are calculated only after the EBDR load
trajectory has been generated, using the same 7-kW reference employed in
the CADR evaluation. The complete EBDR state, incentive mapping, reward,
and elasticity-period specification is provided in \ref{app:ebdr_specification}.

\subsection{Training and evaluation protocol}

\noindent Both CADR and EBDR are trained for 2500 episodes, with each
episode representing one day of 24 hourly decision steps, using the same
chronological data split. At the beginning of each episode, one day is
sampled uniformly from the training period extending from 2 January to
16 June 2018. The period from 17 to 30 June 2018 is reserved exclusively
for validation and is not used for parameter updates. Each method retains
its own state, action, reward, and household-response formulation. During
training, candidate checkpoints are evaluated over all 14 validation days
using greedy action selection. For each method and each independent run,
the checkpoint with the highest mean value of that method's validation
reward is retained. The standard deviation of the validation reward is used
only as a tie-break criterion, and the earlier episode is selected if a tie
still remains. The selected checkpoint is subsequently frozen and used for
all test-period evaluations without further learning.

\medskip

\noindent The DDQN learning hyperparameters shared by CADR and EBDR,
together with the CADR-specific reward settings, are summarised in
Table~\ref{tab:ddqn_settings}. Validation sensitivity analyses supporting
the CADR-specific selected values $\eta_{\mathrm{NN}}=0.07143$ and
$\rho=0.90$ are reported in \ref{app:reward_sensitivity}. For each method, three independent runs are conducted with the
model and environment configuration fixed within that method and only the
random seed varied across runs. Training, validation-based checkpoint
selection, and testing are performed independently for each run. The primary
evaluation is conducted over the complete months of July and August 2018,
while November 2018 is additionally used as a low-demand robustness check.
Performance measures are summarised using the mean and population standard
deviation across the three independent runs.

\begin{table}[!t]
\centering
\caption{Shared DDQN learning hyperparameters and CADR-specific reward settings.}
\label{tab:ddqn_settings}
\footnotesize
\setlength{\tabcolsep}{4pt}
\begin{tabular}{@{}>{\raggedright\arraybackslash}p{0.48\columnwidth}>{\raggedright\arraybackslash}p{0.44\columnwidth}@{}}
\hline
\textbf{Setting} & \textbf{Value} \\
\hline
\multicolumn{2}{l}{\textit{DDQN settings}} \\
Hidden layers & 128 and 64 units, rectified linear unit (ReLU) activation \\
Optimiser & Adam \\
Learning rate & $10^{-4}$ \\
Discount factor, $\gamma$ & 0.99 \\
Replay-buffer capacity & 50,000 transitions \\
Mini-batch size & 256 transitions \\
Exploration schedule & $\epsilon:1.0\rightarrow0.01$ \\
Exploration decay & 0.998 per episode \\
Soft-update coefficient, $\tau$ & 0.003 \\
\hline
\multicolumn{2}{l}{\textit{CADR reward settings}} \\
SP economic weight, $\omega$ & 0.65 \\
EU payment--discomfort weight, $\rho$ & 0.90 \\
Tracking weight, $\lambda_{\mathrm{c}}$ & 0.22164 \\
Smooth-L1 transition parameter, $\delta$ &
0.01476 ($0.1033$~kW equivalent) \\
No-need coefficient, $\eta_{\mathrm{NN}}$ & 0.07143 \\
Capacity-comparison tolerance, $\epsilon_{\mathrm{cap}}$ & $10^{-9}$ kW \\
\hline
\end{tabular}
\end{table}

\medskip

\noindent A representative test day, 27 July 2018, is retained for detailed
hourly illustrations of aggregate load, household-specific incentives, and
appliance-level responses. Here, ``representative'' identifies only the
selected illustrative case and does not imply statistical representativeness
of the complete test period. For CADR, Seed 0 is used because it has the
smallest standardised distance from the three-run July mean when PAR
reduction and capacity-exceedance-hour reduction are considered jointly.
The corresponding EBDR Seed 0 trajectory is shown on the same day for visual
comparison, while the principal performance assessment remains based on the
complete monthly evaluation periods.

\medskip

\noindent The comparative operational assessment uses metrics defined
consistently for both methods, including capacity-exceedance frequency,
cumulative excess energy, mean daily peak demand, daily peak-to-average
ratio (PAR), useful DR energy, and net curtailed energy. CADR is additionally
evaluated in terms of appliance-level load shifting, SP and EU economic
outcomes, household participation, and rebound behaviour. Daily PAR is
calculated as the peak demand divided by the mean demand over the same day.
Capacity-exceedance hours, cumulative excess energy, and useful DR energy
are accumulated over the complete evaluation period, whereas mean load,
daily peak demand, and PAR are calculated for each day and then averaged
across the days of the evaluation period.

\medskip

\noindent A newly created capacity violation is an hour that does not exceed
the capacity threshold in the baseline but exceeds it after demand response.
For CADR, a rebound-induced violation is a post-DR exceedance during an hour
with shifted-in demand for which both the baseline load and the post-DR load
with the shifted-in component removed are at or below the capacity threshold.
This rebound-induced definition is not applicable to EBDR because EBDR does
not model deferred load restoration.

\section{Results and discussion}
\label{sec:results_discussion}

\noindent The performance of the proposed CADR framework is evaluated from
operational, energy-response, and economic perspectives.

\subsection{Overall performance and cross-seed consistency}
\label{sec:overall_performance}

\begin{figure}[!t]
    \centering
    \includegraphics[width=\linewidth]{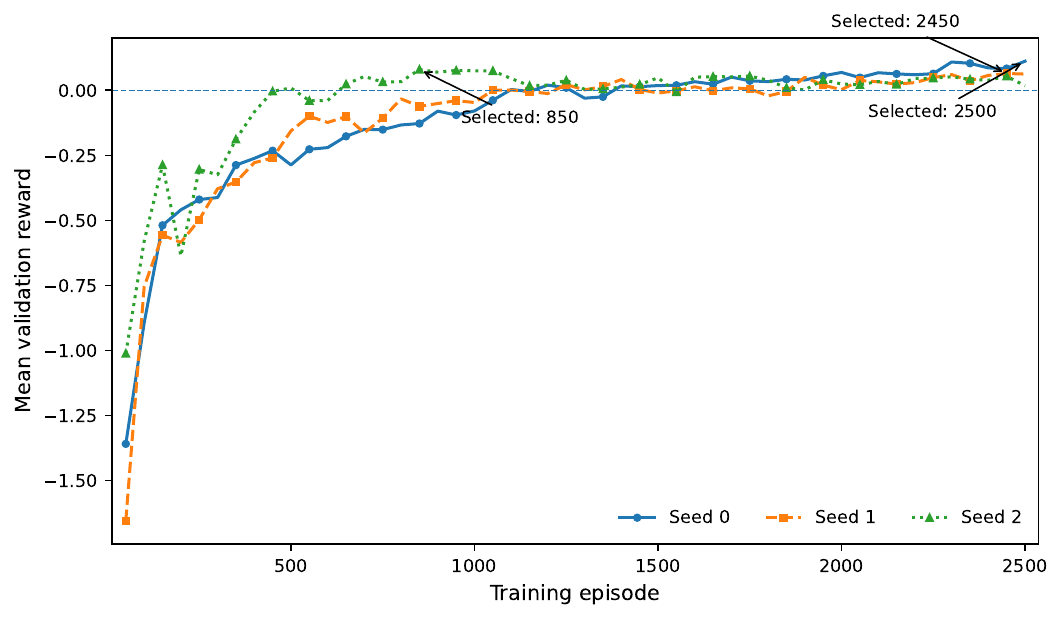}
    \caption{Greedy-policy validation reward across training for three
    independent DDQN runs.}
    \label{fig:validation_three_seeds}
\end{figure}

\noindent Fig.~\ref{fig:validation_three_seeds} shows the greedy-policy
validation-reward trajectories for the three independently trained DDQN runs.
The checkpoint with the highest mean validation reward was selected
independently for each run, occurring at episodes 2500, 2450, and 850 for
Seeds 0, 1, and 2, respectively. The validation rewards increased markedly
during early training and subsequently remained within a relatively bounded
range, although no formal convergence criterion was imposed. To assess whether
the differences in validation behaviour translated into variability in final
performance, the selected CADR models are compared using the principal
aggregate operational indicators. Table~\ref{tab:operational_performance}
summarises the corresponding results across the three independently trained
runs together with the deterministic baseline.

\begin{table*}[!t]
\centering
\caption{Overall operational performance of CADR in July and August.}
\label{tab:operational_performance}
\small
\setlength{\tabcolsep}{5pt}
\renewcommand{\arraystretch}{1.15}

\begin{tabular}{p{0.10\textwidth}p{0.34\textwidth}cc}
\hline
\textbf{Period} &
\textbf{Metric} &
\textbf{Baseline} &
\textbf{CADR (Mean $\pm$ SD)} \\
\hline

July
& Capacity-exceedance hours
& 341
& $192.67 \pm 5.56$ \\

& Cumulative excess energy (kWh)
& 1023.33
& $261.18 \pm 2.00$ \\

& Mean load (kW)
& 6.643
& $5.856 \pm 0.013$ \\

& Mean daily peak demand (kW)
& 12.823
& $9.465 \pm 0.048$ \\

& PAR
& 1.967
& $1.637 \pm 0.004$ \\

& Useful DR energy (kWh)
& --
& $721.32 \pm 4.21$ \\

\hline

August
& Capacity-exceedance hours
& 335
& $147.00 \pm 13.14$ \\

& Cumulative excess energy (kWh)
& 797.59
& $167.58 \pm 19.75$ \\

& Mean load (kW)
& 6.485
& $5.764 \pm 0.018$ \\

& Mean daily peak demand (kW)
& 12.043
& $8.999 \pm 0.090$ \\

& PAR
& 1.888
& $1.575 \pm 0.015$ \\

& Useful DR energy (kWh)
& --
& $597.22 \pm 14.04$ \\

\hline
\end{tabular}

\vspace{2pt}

\begin{minipage}{0.93\textwidth}
\footnotesize
SD denotes the population standard deviation across the three independent runs.
Useful DR energy is the portion of demand reduction used to reduce the pre-action capacity exceedance, capped by the required reduction.
\end{minipage}

\end{table*}

\medskip

\noindent The aggregate results in Table~\ref{tab:operational_performance}
show that CADR substantially reduces, but does not eliminate,
capacity-threshold exceedances in either evaluation month. Relative to the
deterministic baseline, and calculated from unrounded source values,
capacity-exceedance hours decrease by 43.50\% in July and 56.12\% in August,
while cumulative excess energy decreases by 74.48\% and 78.99\%,
respectively. Mean daily peak demand decreases by 26.19\% in July and 25.28\% in
August, with corresponding PAR reductions of 16.74\% and 16.59\%.
These results show that CADR reduces both the frequency and magnitude of
capacity stress while flattening the aggregate load profile. The remaining
exceedances confirm that the 7-kW threshold serves as an operational target
rather than a hard constraint.

\medskip

\noindent Across the three independently trained runs, mean load, mean daily peak demand,
PAR, and useful DR energy remain comparatively consistent, whereas the
residual capacity-exceedance indicators show greater seed-to-seed variability,
particularly in August. No run produces newly created capacity-violating
hours in either month. Overall, the main load-shaping outcomes are therefore
comparatively robust to the training seed, although the exact residual
capacity-exceedance behaviour remains more sensitive. The relationship
between the reduction in aggregate load and appliance-level curtailment is
examined in Section~\ref{sec:capacity_load_management}.

\subsection{Capacity-aware load management and energy-response decomposition}
\label{sec:capacity_load_management}

\noindent To examine how the aggregate improvements reported in
Table~\ref{tab:operational_performance} are achieved,
Table~\ref{tab:energy_decomposition} separates energy curtailment from
temporal load shifting at the appliance level. AC provides the
power-controllable response and is the only source of net energy curtailment,
whereas EV charging and the remaining time-shiftable appliances redistribute
their demand across hours.

\begin{table*}[!t]
\centering
\caption{Appliance-level decomposition of curtailed and shifted energy.}
\label{tab:energy_decomposition}
\small
\setlength{\tabcolsep}{5pt}
\renewcommand{\arraystretch}{1.05}

\begin{tabular}{@{}llccc@{}}
\hline
\textbf{Period} &
\textbf{Appliance} &
\shortstack{\textbf{Curtailment}\\\textbf{(kWh)}} &
\shortstack{\textbf{Shifted out}\\\textbf{(kWh)}} &
\shortstack{\textbf{Shifted in}\\\textbf{(kWh)}} \\
\hline

July
& AC & $585.42 \pm 9.84$ & -- & -- \\
& EV & -- & $124.47 \pm 3.80$ & $124.47 \pm 3.80$ \\
& WM & -- & $7.83 \pm 1.55$ & $7.83 \pm 1.55$ \\
& DW & -- & $65.33 \pm 5.92$ & $65.33 \pm 5.92$ \\
& Dryer & -- & $50.83 \pm 5.04$ & $50.83 \pm 5.04$ \\

\hline

August
& AC & $536.08 \pm 13.24$ & -- & -- \\
& EV & -- & $89.43 \pm 2.92$ & $89.43 \pm 2.92$ \\
& WM & -- & $3.33 \pm 1.01$ & $3.33 \pm 1.01$ \\
& DW & -- & $58.67 \pm 11.11$ & $58.67 \pm 11.11$ \\
& Dryer & -- & $25.67 \pm 3.86$ & $25.67 \pm 3.86$ \\

\hline
\end{tabular}

\end{table*}

\medskip

\noindent The decomposition confirms that the decrease in mean load reported
in Table~\ref{tab:operational_performance} represents genuine net
curtailment rather than the removal of temporally shifted demand. For every
seed in both July and August, the total monthly reduction in aggregate energy
is equal, within numerical precision, to the AC curtailment. The
time-shiftable appliances contribute no net reduction in monthly energy
consumption because their deferred demand is subsequently restored. Thus,
the reduction in average demand results from the power-controllable load,
whereas the time-shiftable appliances contribute by redistributing energy
away from less favourable hours.

\medskip

 \noindent A key result concerns the rebound, or secondary-peak, effect
associated with load shifting. For every time-shiftable appliance,
shifted-out and shifted-in energy are exactly equal across all seeds and both
evaluation months, confirming energy conservation during shifting. No
rebound-induced or newly created capacity violation occurs in any of the six
seed--month evaluations. Moreover, the maximum aggregate post-DR load during
shifted-in hours is exactly 7~kW, showing that the reintroduced demand does
not create a secondary capacity peak.
\medskip

 \noindent
This outcome results from the combined effect of the learned incentive signals
and the capacity-aware feasibility rules of the HEMS. These rules exclude
rescheduling actions that would create a new capacity-threshold exceedance
and apply a capacity margin to interruptible shifting. The result should
therefore not be attributed to the learned policy alone. The state
representation also retains earlier scheduling and incentive information for
use in subsequent decisions. Although residual exceedances from the original
high-demand conditions remain, the redistribution of deferred demand does not
introduce new peaks during the evaluated periods.

\medskip

\noindent The low-demand November robustness check provides an additional
assessment of capacity-aware behaviour under substantially weaker system
stress. Only four capacity-exceedance hours are present in the November baseline,
and CADR resolves three of them in each independent run. The corresponding
useful DR energy is approximately 6.91~kWh over the month, while no newly
created capacity violation occurs. Compared with the much larger response observed in July
and August, this limited intervention indicates that the framework does not
induce substantial demand adjustment when capacity stress is largely absent.

\subsection{Representative-day operational behaviour}
\label{sec:representative_day}

\begin{figure*}[!t]
    \centering
    \includegraphics[width=\textwidth]
    {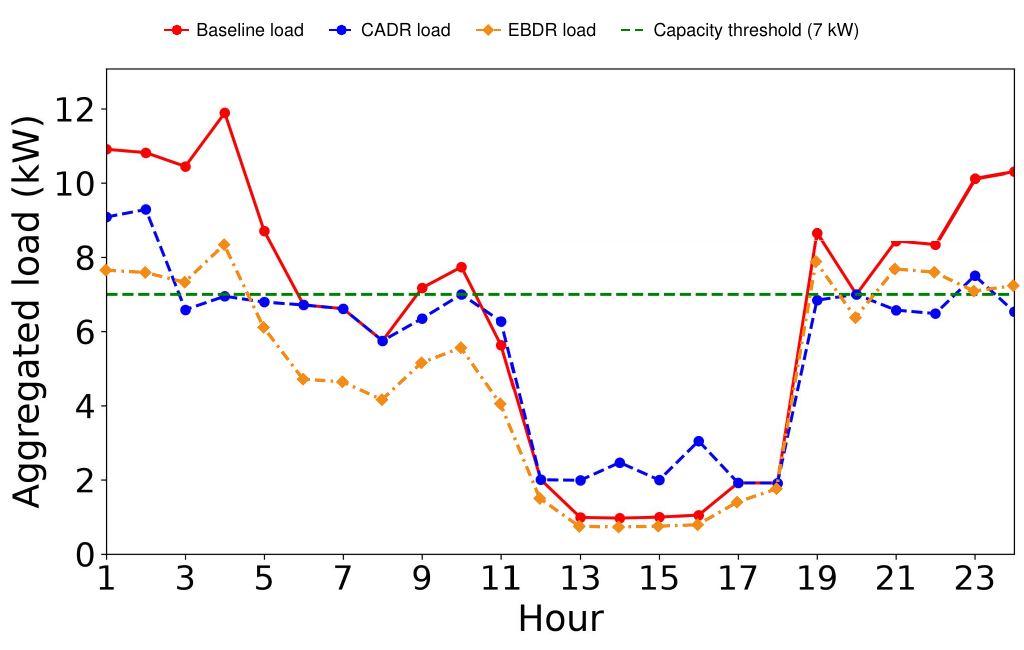}
    \caption{Baseline, CADR, and EBDR aggregate residential load on the
    representative test day (27 July 2018, Seed 0), relative to the 7-kW
    operational capacity target.}
    \label{fig:aggregate_load_day208}
\end{figure*}

\noindent The hourly operation of CADR is illustrated for 27 July 2018
using Seed 0, together with the corresponding EBDR response for comparison.
Fig.~\ref{fig:aggregate_load_day208} shows the aggregate load profiles over
the representative test day. CADR reduces the daily peak from 11.89~kW to
9.29~kW, decreases the number of capacity-exceedance hours from 12 to 3,
and reduces cumulative excess above 7~kW from 29.56 to 4.87~kWh.
EBDR lowers the peak further to 8.32~kW but leaves 9 capacity-exceedance
hours and 5.27~kWh of cumulative excess. The full-period comparison between
the two methods is reported in Section~\ref{sec:ebdr_comparison}.

\begin{figure*}[!t]
    \centering
    \includegraphics[width=\textwidth]
    {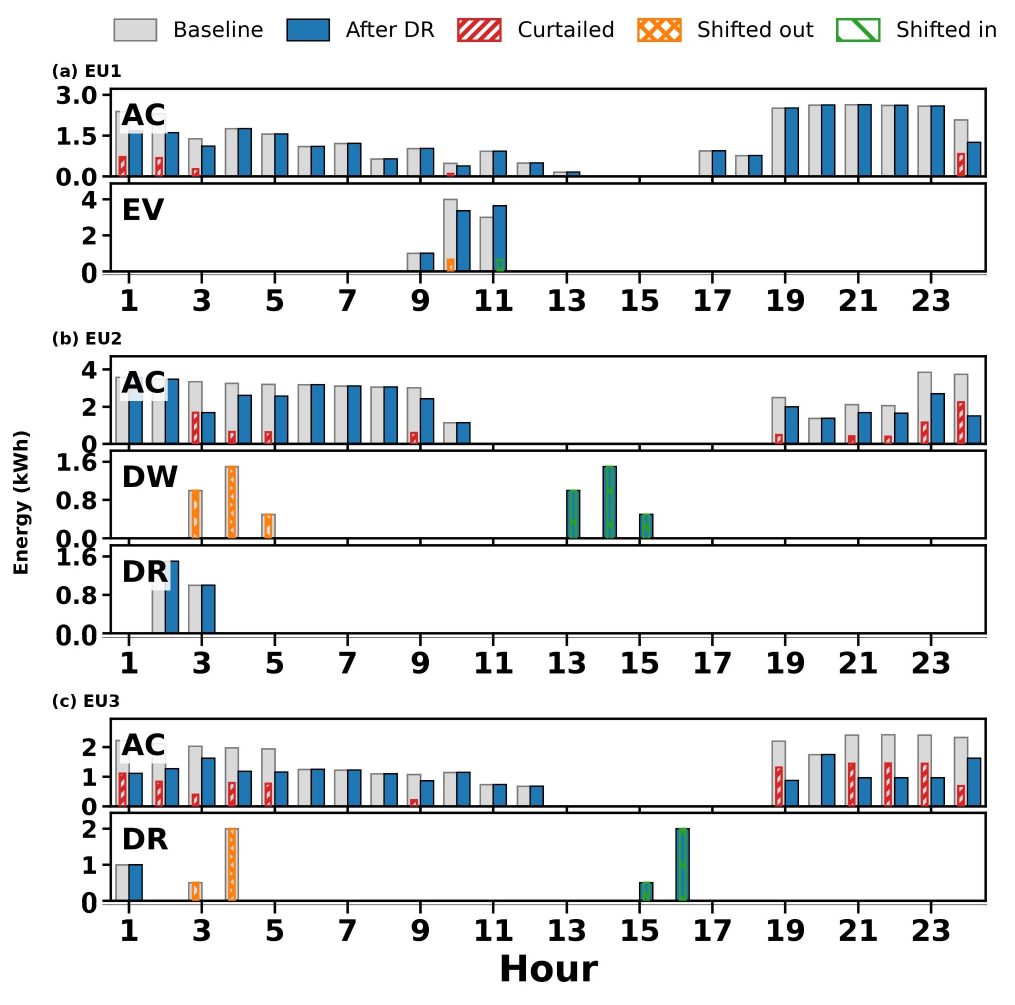}
    \caption{Appliance-level curtailment and load shifting under CADR for
    the three EUs on the representative test day (27 July 2018, Seed 0).}
    \label{fig:device_schedule_day208}
\end{figure*}

\medskip

\noindent Fig.~\ref{fig:device_schedule_day208} shows how the CADR
aggregate response is produced through different combinations of appliance
flexibility across the three EUs. AC curtailment occurs in all three
households, with daily curtailed energy ranging from 2.62~kWh for EU 1 to
10.49~kWh for EU 3. EU 1 also shifts 0.64~kWh of EV charging, while EU 2
reschedules 3.00~kWh of dishwasher demand and EU 3 shifts 2.50~kWh of dryer
demand. These differences illustrate how the aggregate response is produced
through household-specific combinations of curtailment and temporal load
shifting.

\medskip

\noindent Total shifted-out and shifted-in energy are equal at 6.14~kWh
over the representative test day, confirming that shifted demand is
redistributed rather than removed. Shifted-in demand occurs during hours
11 and 13--16, and the maximum aggregate post-DR load during these hours is
6.27~kW, remaining below the 7-kW target. No rebound-induced or newly
created capacity violations occur on this day. Deferred demand is therefore
restored during lower-load periods without creating a secondary capacity
peak.

\medskip

\noindent Household-level wholesale-price, incentive-rate, and consumption
profiles for the representative test day are provided in
\ref{app:household_profiles}. The profiles show that CADR incentive
activity is concentrated around hours requiring load reduction relative to
the capacity target rather than simply following the highest wholesale-price
hours. The incentive timing also differs across the three EUs, consistent
with the heterogeneous appliance-level responses shown in
Fig.~\ref{fig:device_schedule_day208}.

\medskip

\noindent Overall, the representative day illustrates the different
response patterns of the two approaches. EBDR produces a stronger
curtailment-based reduction in the daily peak, whereas CADR combines
curtailment with temporal load shifting and leaves fewer capacity-exceedance
hours. The monthly comparison in Section~\ref{sec:ebdr_comparison} is used
for the main quantitative assessment.

\subsection{Economic and household-level outcomes}
\label{sec:economic_household_outcomes}

\noindent Following the operational analysis in
Section~\ref{sec:capacity_load_management}, this subsection examines the
economic outcomes for the SP and the EUs and the distribution of demand
response across the three households.  DR energy, SP economic value, and EU utility are calculated using
Eqs.~\eqref{eq:baseline_reduction}, \eqref{eq:SP_value}, and
\eqref{eq:EU_utility}, respectively. Table~\ref{tab:economic_outcomes}
presents the corresponding average daily results for July and August.

\begin{table*}[!t]
\centering
\caption{Average daily economic outcomes of the CADR framework in July and August.}
\label{tab:economic_outcomes}
\small
\setlength{\tabcolsep}{2pt}
\renewcommand{\arraystretch}{1.08}

\textit{Panel A. End-user economic performance}

\vspace{2pt}

\begin{tabular}{@{}llcccc@{}}
\hline
\textbf{Period} &
\textbf{EU} &
\shortstack{\textbf{DR energy}\\\textbf{(kWh/day)}} &
\shortstack{\textbf{$\rho$-weighted}\\\textbf{incentive benefit}\\\textbf{(cent/day)}} &
\shortstack{\textbf{$(1-\rho)$-weighted}\\\textbf{dissatisfaction}\\\textbf{(cent/day)}} &
\shortstack{\textbf{EU utility}\\\textbf{(cent/day)}} \\
\hline

July
& EU 1
& $10.22 \pm 0.98$
& $18.44 \pm 5.58$
& $3.06 \pm 0.45$
& $15.38 \pm 5.75$ \\

& EU 2
& $9.45 \pm 0.22$
& $10.71 \pm 1.12$
& $2.47 \pm 0.62$
& $8.25 \pm 1.71$ \\

& EU 3
& $7.12 \pm 0.85$
& $8.49 \pm 1.28$
& $1.28 \pm 0.28$
& $7.20 \pm 1.36$ \\

& \textbf{Total}
& $\mathbf{26.80 \pm 0.66}$
& $\mathbf{37.64 \pm 3.71}$
& $\mathbf{6.81 \pm 0.58}$
& $\mathbf{30.83 \pm 3.47}$ \\

\hline

August
& EU 1
& $8.00 \pm 1.07$
& $9.83 \pm 3.21$
& $0.77 \pm 0.10$
& $9.06 \pm 3.12$ \\

& EU 2
& $8.39 \pm 0.68$
& $8.14 \pm 0.83$
& $2.17 \pm 0.78$
& $5.97 \pm 1.44$ \\

& EU 3
& $6.59 \pm 0.47$
& $7.43 \pm 1.12$
& $0.93 \pm 0.12$
& $6.50 \pm 1.24$ \\

& \textbf{Total}
& $\mathbf{22.98 \pm 0.89}$
& $\mathbf{25.40 \pm 2.91}$
& $\mathbf{3.87 \pm 0.75}$
& $\mathbf{21.53 \pm 2.25}$ \\

\hline
\end{tabular}

\vspace{7pt}

\textit{Panel B. Service-provider economic performance}

\vspace{2pt}

\begin{tabular}{@{}llc@{}}
\hline
\textbf{Period} &
\textbf{SP metric} &
\shortstack{\textbf{Average daily value}\\\textbf{(cent/day)}} \\
\hline

July
& Wholesale value of DR energy
& $78.37 \pm 5.32$ \\

& Incentive cost of DR energy
& $41.82 \pm 4.12$ \\

& \textbf{SP economic value}
& $\mathbf{36.55 \pm 6.60}$ \\

\hline

August
& Wholesale value of DR energy
& $53.61 \pm 5.57$ \\

& Incentive cost of DR energy
& $28.22 \pm 3.23$ \\

& \textbf{SP economic value}
& $\mathbf{25.39 \pm 3.90}$ \\

\hline
\end{tabular}

\vspace{3pt}

\end{table*}

\medskip

\noindent Table~\ref{tab:economic_outcomes} shows that the three EUs jointly
provide $26.80 \pm 0.66$~kWh/day of DR energy in July and
$22.98 \pm 0.89$~kWh/day in August. The corresponding total EU utility is
$30.83 \pm 3.47$~cent/day in July and $21.53 \pm 2.25$~cent/day in August,
remaining positive after the weighted dissatisfaction term is deducted from
the weighted incentive benefit in every run. For the SP, the wholesale
value of DR energy exceeds the corresponding incentive cost in every
individual run in both evaluation months, giving an SP economic value of
$36.55 \pm 6.60$~cent/day in July and $25.39 \pm 3.90$~cent/day in August.

\medskip

\noindent The economic outcomes show greater seed-to-seed variation than the
aggregate load-management outcomes reported earlier. In particular, the SP
economic value varies more across the independently trained runs than the
mean load, mean daily peak demand, and PAR. Household incentive benefits and EU utility
also vary between runs. This indicates that similar aggregate physical
responses can be obtained with different distributions of economic outcomes
across independently trained policies, without implying that the underlying
economic accounting becomes inconsistent in any run.

\medskip

\noindent The DR energy values in Table~\ref{tab:economic_outcomes}
describe the magnitude of each household's response but not how frequently
each household participates. Table~\ref{tab:household_participation}
therefore reports each EU's share of total DR energy together with the
fraction of evaluation hours in which that EU provides a non-zero demand
response.

\begin{table*}[!t]
\centering
\caption{Distribution of DR energy and participation across the three EUs.}
\label{tab:household_participation}
\small
\setlength{\tabcolsep}{8pt}
\renewcommand{\arraystretch}{1.08}

\begin{tabular}{@{}llcc@{}}
\hline
\textbf{Period} &
\textbf{EU} &
\shortstack{\textbf{DR energy share}\\\textbf{(\%)}} &
\shortstack{\textbf{Participation hours}\\\textbf{(\%)}} \\
\hline

July
& EU 1
& $38.1 \pm 3.1$
& $38.80 \pm 5.02$ \\

& EU 2
& $35.3 \pm 0.6$
& $34.77 \pm 3.88$ \\

& EU 3
& $26.6 \pm 3.4$
& $35.48 \pm 5.14$ \\

\hline

August
& EU 1
& $34.7 \pm 3.7$
& $38.80 \pm 4.12$ \\

& EU 2
& $36.5 \pm 2.3$
& $30.20 \pm 5.95$ \\

& EU 3
& $28.8 \pm 3.2$
& $33.29 \pm 4.13$ \\

\hline
\end{tabular}

\vspace{3pt}

\begin{minipage}{0.82\textwidth}
\footnotesize
DR energy share denotes each EU's contribution to the total DR energy.
Participation hours denote the fraction of evaluation hours with non-zero
household demand response.
\end{minipage}

\end{table*}

\FloatBarrier

\medskip

\noindent Table~\ref{tab:household_participation} shows that participation is
distributed across all three EUs. Across the six seed-month evaluations,
individual shares of DR energy range from 24.0\% to 40.6\%, while non-zero
participation occurs in 25.3\% to 45.8\% of the evaluation hours. No EU is
excluded from the response and no single EU consistently dominates the
aggregate response.

\medskip

\noindent EU 3 contributes a comparatively smaller share of DR energy in most
runs, with mean shares of 26.6\% in July and 28.8\% in August. Its
participation frequency, however, remains comparable with those of the other
EUs. In July, for example, EU 3 participates in $35.48 \pm 5.14$\% of the
evaluation hours, which is slightly higher than the corresponding value for
EU 2 despite its smaller DR energy share. This difference shows that the
magnitude of a household's contribution and the frequency of its
participation describe different aspects of the response. Overall, all
three EUs contribute materially to DR energy in both evaluation months,
although the exact distribution varies across the independently trained
runs.

\subsection{Comparison with the EBDR benchmark}
\label{sec:ebdr_comparison}

\noindent Table~\ref{tab:ebdr_comparison} compares CADR with the
capacity-blind EBDR benchmark over the two primary test months. EBDR leaves
fewer capacity-exceedance hours and produces slightly more useful DR energy
in both July and August. However, the remaining cumulative excess is lower
under CADR, while the mean daily peak is similar in July and slightly lower
under CADR in August.

\begin{table*}[!t]
\centering
\caption{Comparison of EBDR and CADR over the primary test periods.}
\label{tab:ebdr_comparison}
\small
\setlength{\tabcolsep}{3pt}
\renewcommand{\arraystretch}{1.10}

\begin{tabular}{p{0.10\textwidth}p{0.33\textwidth}ccc}
\hline
\textbf{Period} &
\textbf{Metric} &
\textbf{Baseline} &
\textbf{EBDR} &
\textbf{CADR} \\
\hline

July
& Residual capacity-exceedance hours
& 341
& $176.67 \pm 0.47$
& $192.67 \pm 5.56$ \\

& Cumulative excess above 7 kW (kWh)
& 1023.33
& $285.23 \pm 2.01$
& $261.18 \pm 2.00$ \\

& Mean daily peak demand (kW)
& 12.823
& $9.447 \pm 0.013$
& $9.465 \pm 0.048$ \\

& PAR
& 1.967
& $1.937 \pm 0.005$
& $1.637 \pm 0.004$ \\

& Useful DR energy (kWh)
& --
& $738.10 \pm 2.01$
& $721.32 \pm 4.21$ \\

& Net curtailed energy (kWh)
& --
& $1265.83 \pm 13.98$
& $585.42 \pm 9.84$ \\

\hline

August
& Residual capacity-exceedance hours
& 335
& $122.33 \pm 1.89$
& $147.00 \pm 13.14$ \\

& Cumulative excess above 7 kW (kWh)
& 797.59
& $188.58 \pm 2.06$
& $167.58 \pm 19.75$ \\

& Mean daily peak demand (kW)
& 12.043
& $9.132 \pm 0.018$
& $8.999 \pm 0.090$ \\

& PAR
& 1.888
& $1.911 \pm 0.005$
& $1.575 \pm 0.015$ \\

& Useful DR energy (kWh)
& --
& $609.01 \pm 2.06$
& $597.22 \pm 14.04$ \\

& Net curtailed energy (kWh)
& --
& $1232.24 \pm 15.59$
& $536.08 \pm 13.24$ \\

\hline
\end{tabular}

\vspace{2pt}
\begin{minipage}{0.93\textwidth}
\footnotesize
For CADR, net curtailed energy corresponds to AC curtailment because temporally shifted demand is fully restored; for the curtailment-only EBDR benchmark, it is equal to total curtailed energy. Useful DR energy follows the definition in Table~\ref{tab:operational_performance}.
\end{minipage}

\end{table*}

\FloatBarrier

\medskip

\noindent The main difference is the amount and timing of the response.
EBDR uses more than twice the net curtailed energy of CADR in both months,
while providing only slightly more useful DR. CADR also produces lower
cumulative excess and a substantially lower PAR. In August, EBDR slightly
increases PAR relative to the baseline, whereas CADR reduces it. Thus,
reducing the number of exceedance hours does not by itself indicate a better
overall load profile.

\medskip

\noindent EBDR also responds when no reduction is required relative to the
7-kW target. It applies at least one non-zero household action in every
baseline no-need hour in both July and August, producing approximately
363 and 410~kWh of curtailment during these hours, respectively. This
behaviour is even clearer in November. Although only four baseline hours
exceed 7~kW, EBDR curtails about 324~kWh over the month, while only
8.34~kWh is classified as useful DR. CADR shows a much more limited
response under the same low-demand conditions, as discussed in
Section~\ref{sec:capacity_load_management}.

\medskip

\noindent Overall, EBDR achieves fewer residual exceedance hours and
slightly more useful DR, but does so through substantially greater
curtailment. CADR instead produces lower cumulative excess, less net energy
curtailment, and a more favourable aggregate load shape. These results are
consistent with a response that is more closely aligned with the operational
capacity target. However, CADR and EBDR also use different household-response
models, so the observed differences cannot be attributed to capacity
awareness alone.

\section{Conclusion and future work}

\noindent This paper presented a capacity-aware incentive-based demand
response framework for residential demand management. The proposed CADR
framework coordinates household-specific incentive decisions with
appliance-level HEMS responses that combine power curtailment and
energy-conserving load shifting. The state representation additionally
retains information from earlier appliance-scheduling decisions, including
deferred loads and their associated incentive information, while the reward
guides aggregate demand relative to an operational capacity target without
treating it as a hard constraint.

\medskip

\noindent Across three independently trained runs, CADR reduced
capacity-exceedance hours by 43.50\% in July and 56.12\% in August, while
cumulative excess energy decreased by 74.48\% and 78.99\%, respectively.
Mean daily peak demand and PAR were also reduced in both months. Shifted-out demand was
fully restored, and no rebound-induced or newly created capacity violation
was observed in any of the six seed--month evaluations. The economic analysis
also showed positive SP economic value and EU utility in every run. Household participation also remained distributed across all three EUs, with no single household consistently dominating the aggregate response. Compared
with the capacity-blind EBDR benchmark, EBDR produced fewer residual
exceedance hours and slightly more useful DR, but required more than twice
the net curtailed energy. CADR instead produced lower cumulative excess and
a substantially lower PAR. Since the two approaches also differ in their
household-response models, these differences should not be attributed to
capacity awareness alone.

\medskip

\noindent Future work will examine the scalability of the framework to
larger populations of residential EUs, as the present study is limited to
three participating households and the joint action space increases with the
number of EUs. Cluster-based coordination is one possible extension for
reducing the action space while retaining heterogeneous household
flexibility. The present framework also evaluates aggregate demand relative
to an operational capacity target and does not model feeder-level power-flow,
voltage, or other distribution-network constraints. Future studies will
therefore extend CADR to explicit distribution-network models and evaluate
the framework across larger residential populations and broader seasonal and
operating conditions.

\appendix

\section{LSTM forecasting model}
\label{app:lstm_forecasting}

\noindent One-step-ahead wholesale-price and residential-load forecasts are
used as DDQN inputs. A separate LSTM is used for price forecasting and for
each participating EU, with the aggregate load forecast obtained by summing
the household forecasts. The trained models remain fixed during the DDQN
experiments~\cite{memarzadeh2021short}. Their inputs and common settings are
summarised in Table~\ref{tab:app_lstm_settings}.

\begin{table}[H]
\centering
\caption{LSTM forecasting inputs and settings.}
\label{tab:app_lstm_settings}
\small
\begin{tabular}{lp{0.58\columnwidth}}
\hline
\textbf{Setting} & \textbf{Value} \\
\hline
Calendar inputs &
Month, day of week, hour, holiday, weekend \\
Historical inputs &
Target values at $h-1$, $h-2$, $h-3$, $h-24$, $h-25$, $h-26$,
$h-48$, $h-49$, and $h-50$ \\
LSTM layers / hidden units & 2 / 64 \\
Dropout & 0.2 \\
Input window / horizon & 24 h / 1 h \\
Optimiser / loss & Adam / mean squared error \\
\hline
\end{tabular}
\end{table}

\begin{figure}[H]
    \centering
    \includegraphics[width=0.95\textwidth]{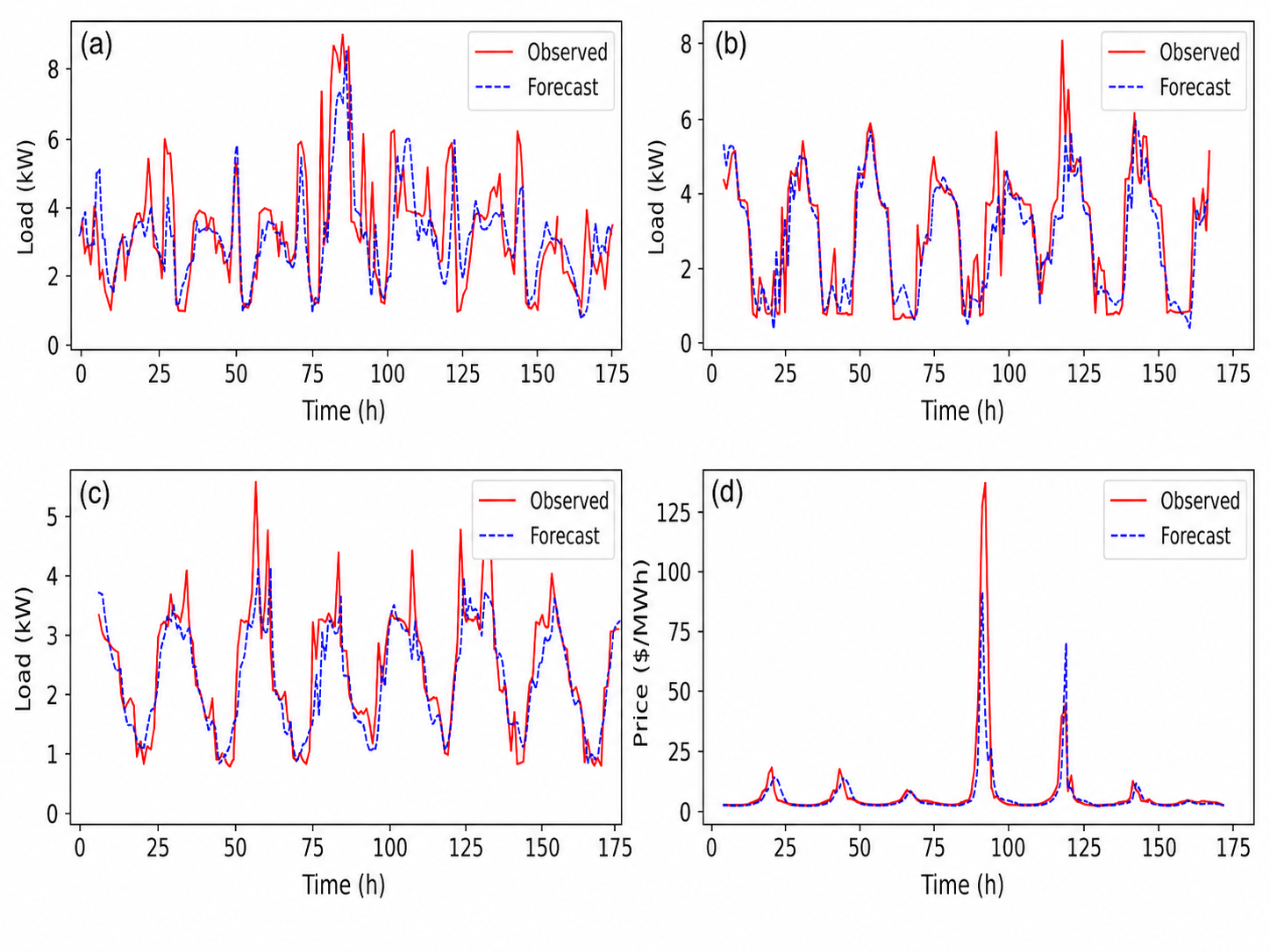}
    \caption{Observed and forecasted household load profiles for EU 1, EU 2, and EU 3, together with the observed and forecasted wholesale price, from 23 to 29 July 2018.}
    \label{fig:app_lstm_forecasts}
\end{figure}

\medskip
\noindent Historical price values are used for the price model and
household-load values for each load model
~\cite{choi2021deep,abumohsen2023electrical}. Forecasting results for
23--29 July 2018 are shown in
Fig.~\ref{fig:app_lstm_forecasts}.
The price forecast is converted from \$/MWh to cent/kWh before being
supplied to the DDQN.

\noindent Forecasting accuracy is reported using mean absolute error (MAE) and
mean absolute percentage error (MAPE) in Table~\ref{tab:app_forecast_accuracy}.

\begin{table}[H]
\centering
\caption{Accuracy of the LSTM forecasting models.}
\label{tab:app_forecast_accuracy}
\small
\begin{tabular}{lcc}
\hline
\textbf{Forecasting target} & \textbf{MAE} & \textbf{MAPE (\%)} \\
\hline
Wholesale electricity price & 1.87 & 0.53 \\
EU 1 load, household 661 & 0.90 & 0.93 \\
EU 2 load, household 3039 & 0.72 & 0.78 \\
EU 3 load, household 8565 & 0.41 & 0.24 \\
\hline
\end{tabular}
\vspace{2pt}
\begin{minipage}{0.88\columnwidth}
\footnotesize
MAE is reported in \$/MWh for the wholesale-price forecast and in kW for
the household-load forecasts; MAPE is reported in percent.
\end{minipage}

\end{table}


\section{State and reward normalisation}
\label{app:normalisation}

\noindent Training-derived normalisation statistics remain fixed during
validation and testing. The prescribed capacity target is
$L^{\mathrm{cap}}=7$~kW, while $p^{\mathrm{clip}}=80$~cent/kWh limits
extreme price spikes; in the training data it lies just above the
99.9th percentile (76.80~cent/kWh).

\begin{table}[!t]
\centering
\caption{Normalisation of the DDQN state variables.}
\label{tab:app_state_normalisation}
\footnotesize
\setlength{\tabcolsep}{3pt}
\begin{tabular}{
>{\raggedright\arraybackslash}p{0.26\columnwidth}
>{\raggedright\arraybackslash}p{0.38\columnwidth}
>{\raggedright\arraybackslash}p{0.28\columnwidth}}
\hline
\textbf{State group} &
\textbf{Included quantities} &
\textbf{Transformation} \\
\hline

Household demand and flexibility &
Pre-action household load and available PC, EV, and TS-NI demand &
Division by $L^{\mathrm{cap}}$ \\

Committed load and reduction &
Shifted-in load and reductions fixed by earlier decisions &
Division by $L^{\mathrm{cap}}$ \\

Locked payments &
Payments fixed by earlier scheduling decisions &
Division by $L^{\mathrm{cap}}p^{\mathrm{clip}}$ \\

Forecasted wholesale price &
One-step-ahead price forecast, $\widehat{p}_h$ &
\shortstack[l]{$\log[1+\min($\\$\max(\widehat{p}_h,0),p^{\mathrm{clip}})]$} \\

Time information &
Zero-based hour index, $h\in\{0,\ldots,H-1\}$ &
$h/(H-1)$ \\

Aggregate load information &
Aggregate pre-action load and required reduction &
Division by $L^{\mathrm{cap}}$ \\

Binary indicators &
Holiday, weekend, and reduction-need indicators &
Retained as 0 or 1 \\
\hline
\end{tabular}
\end{table}

\medskip
\noindent The economic reference scale is
$S^{\mathrm{econ}}
=L^{\mathrm{cap}}Q_{0.95}(p^{\mathrm{train}})
=32.8526$,
where $Q_{0.95}$ denotes the training-period 95th percentile.
Let $P_h=\sum_{n=1}^{N}P_{n,h}$ denote the aggregate incentive
payment. The reward-specific quantities are

\begin{equation}
\Delta E^{\mathrm{use}}_h
=
\min
\left(
\sum_{n=1}^{N}\Delta E_{n,h},
d_h
\right),
\label{eq:useful_DR}
\end{equation}

\begin{equation}
\widetilde{V}^{\mathrm{SP}}_h
=
\frac{
p_h\Delta E^{\mathrm{use}}_h-P_h
}{
S^{\mathrm{econ}}
},
\label{eq:reward_SP_component}
\end{equation}

\begin{equation}
\widetilde{U}^{\mathrm{EU}}_h
=
\rho\frac{P_h}{S^{\mathrm{econ}}}
-
(1-\rho)\widetilde{C}^{\mathrm{dis}}_h,
\label{eq:reward_EU_component}
\end{equation}

\noindent where $d_h$ is the pre-action reduction required to reach the
capacity threshold. Because the decision interval is one hour, its numerical
value in kW is also the corresponding hourly energy requirement in kWh.
Dissatisfaction is normalised separately by the training-period
95th percentile for the PC, EV (TS-I), and TS-NI classes, and the three
normalised values are averaged to obtain
$\widetilde{C}^{\mathrm{dis}}_h$. These reward quantities differ from the
full quantities used to report $V^{\mathrm{SP}}$ and $U_n$. The no-need
term requires no additional normalisation because it uses the mean
dimensionless action level.

\medskip
\noindent Reward scaling and derived coefficients use only pre-test
information. Using the validation-selected $\rho=0.90$, the condition
$\omega-\rho(1-\omega)\geq0.5\omega$ gives
$\omega\geq0.642857$; the rounded value $\omega=0.65$ is used.
The tracking weight matches the training-period 95th-percentile magnitudes
of the economic and tracking terms, giving
$\lambda_{\mathrm{c}}=0.1388309/0.6263854=0.22164$.

\medskip
\noindent The $0.1033$~kW physical tracking deadband is obtained from the
smallest positive controllable-power adjustment evaluated at the median
active PC load in the training data. Normalising by
$L^{\mathrm{cap}}=7$~kW gives the Smooth-L1 transition parameter
$\delta=0.1033/7=0.01476$.

\FloatBarrier

\section{Household- and appliance-specific dissatisfaction coefficients}
\label{app:dissatisfaction_coefficients}

\noindent Household-specific coefficients are generated once and kept fixed
throughout training, validation, testing, and all independent DDQN runs.
For AC, EV, washing machine, dishwasher, and dryer, respectively, the
distribution means are 3.50, 0.05, 0.40, 0.20, and 0.10; the standard
deviations are 2.00, 0.10, 0.10, 0.10, and 0.10; and the minimum values are
1.00, 0.01, 0.01, 0.01, and 0.01. The resulting dissatisfaction quantities are expressed in
cent-equivalent units under the EU-utility convention used in the main text

\begin{table}[!t]
\centering
\caption{Household- and appliance-specific dissatisfaction coefficients.}
\label{tab:app_dissatisfaction_coefficients}
\small
\begin{tabular}{llccc}
\hline
\textbf{Appliance} &
\textbf{Type} &
\textbf{EU 1 (661)} &
\textbf{EU 2 (3039)} &
\textbf{EU 3 (8565)} \\
\hline
Air conditioner & PC & 3.75146 & 4.22319 & 2.25345 \\
Electric vehicle & TS-I & 0.03679 & 0.18040 & 0.05413 \\
Washing machine & TS-NI & 0.46404 & 0.49471 & 0.16750 \\
Dishwasher & TS-NI & 0.21049 & 0.12963 & 0.17812 \\
Dryer & TS-NI & 0.04643 & 0.01000 & 0.01000 \\
\hline
\end{tabular}
\end{table}

\FloatBarrier

\section{EBDR benchmark specification}
\label{app:ebdr_specification}

\noindent The EBDR state contains 12 variables: the three household baseline
loads, log-clipped wholesale price, hourly elasticity, normalised hour,
aggregate baseline load, holiday and weekend indicators, and three
off-/mid-/on-peak indicators. No capacity-related variable is included.
Each household selects from five action levels
$a_{n,h}\in\{0,0.25,0.50,0.75,1\}$, giving $5^3=125$ joint actions.
The off-peak, mid-peak, and on-peak periods are hours
$0$--$6$ and $22$--$23$, $7$--$16$, and $17$--$21$, respectively.

\medskip

\noindent Let $p^{+}_{d}$ denote the minimum strictly positive wholesale
price on day $d$. The hourly incentive rate is
\begin{equation}
\lambda_{n,h}
=
0.3p^{+}_{d}
+
a_{n,h}\left(p^{+}_{d}-0.3p^{+}_{d}\right).
\end{equation}
For $a_{n,h}=0$, the response and actual incentive payment are zero.
The EBDR reward is
\begin{align}
R^{\mathrm{SP}}_{h}
&=
p_h\sum_n\Delta E^{\mathrm{EBDR}}_{n,h}
-
\sum_n\lambda_{n,h}\Delta E^{\mathrm{EBDR}}_{n,h},\\
D_{n,h}
&=
\tfrac{1}{2}\mu_n(\Delta E^{\mathrm{EBDR}}_{n,h})^2
+\kappa\Delta E^{\mathrm{EBDR}}_{n,h},\\
R^{\mathrm{EU}}_{n,h}
&=
\rho\lambda_{n,h}\Delta E^{\mathrm{EBDR}}_{n,h}
-(1-\rho)D_{n,h},\\
R^{\mathrm{EBDR}}_{h}
&=
\alpha R^{\mathrm{SP}}_{h}
+(1-\alpha)\sum_nR^{\mathrm{EU}}_{n,h},
\end{align}
with $\alpha=0.5$, $\rho=0.9$, $\mu_n=\{0.3,0.6,0.9\}$, and
$\kappa=0.1$. The reward is not normalised and contains no capacity-tracking
or no-need term. The best validation checkpoints for Seeds 0--2 were
episodes 650, 1350, and 750, respectively.

\FloatBarrier

\section{Reward-parameter sensitivity analysis}
\label{app:reward_sensitivity}

\noindent\textbf{No-need coefficient.}
The sensitivity analysis considered four values of $\eta_{\mathrm{NN}}$:
0, 0.01429, 0.03571, and 0.07143, using seed 0, 2500 episodes, training
days 2--167, and validation days 168--181.
Because the coefficient changes the reward definition, comparison was based
on no-need behaviour and operational tracking rather than validation reward.

\begin{table}[!htbp]
\centering
\caption{Validation sensitivity to the no-need coefficient.}
\label{tab:app_no_need_sensitivity}
\footnotesize
\setlength{\tabcolsep}{2.5pt}
\renewcommand{\arraystretch}{1.10}
\begin{tabular}{ccccccc}
\hline
$\eta_{\mathrm{NN}}$ &
\shortstack{Violation\\steps} &
\shortstack{Cumulative\\excess (kWh)} &
\shortstack{Useful DR\\(kWh)} &
\shortstack{Tracking\\MAE (kWh)} &
\shortstack{Unnecessary\\offers} &
\shortstack{Zero action in\\no-need states} \\
\hline
0       & 40 & 41.979 & 99.601  & 0.224 & 225 & 5/20 \\
0.01429 & 41 & 39.210 & 103.728 & 0.198 & 198 & 6/20 \\
0.03571 & 36 & 40.808 & 100.922 & 0.205 & 170 & 6/20 \\
0.07143 & 38 & 37.624 & 106.138 & 0.179 & 8   & 20/20 \\
\hline
\end{tabular}
\end{table}

\noindent Metrics are calculated over the complete 14-day validation period,
except the final column, which uses 20 controlled no-need states.
$\eta_{\mathrm{NN}}=0.07143$ gave zero action in all 20 states, only eight
unnecessary offers, the lowest cumulative excess and tracking MAE, and the
highest useful DR; $\eta_{\mathrm{NN}}=0.03571$ produced two fewer violation
steps. The no-need penalty was zero for all 4625 evaluated overload-state
actions for every coefficient. Therefore, $0.07143$ was selected among the
four tested values.

\medskip

\noindent\textbf{EU-weight coefficient.}
The same training and validation protocol was used to examine
$\rho\in\{0.1,\,0.3,\,0.5,\,0.7,\,0.9\}$ while keeping all other model
and environment settings fixed. Because $\rho$ changes the weighting of the
EU-related reward component, validation reward was used only for checkpoint
selection within each run and not for comparison across values of $\rho$.

\begin{table}[!htbp]
\centering
\caption{Validation sensitivity to the EU-weight coefficient.}
\label{tab:app_rho_sensitivity}
\footnotesize
\setlength{\tabcolsep}{2.5pt}
\renewcommand{\arraystretch}{1.10}
\begin{tabular}{ccccccc}
\hline
$\rho$ &
\shortstack{Violation\\steps} &
\shortstack{Cumulative\\excess (kWh)} &
\shortstack{Useful DR\\(kWh)} &
\shortstack{Incentive\\payment (cent)} &
\shortstack{Raw\\dissatisfaction} &
\shortstack{Unnecessary\\offers} \\
\hline
0.1 & 51 & 60.27 & 80.61  & 74.66  & 564.16 & 31 \\
0.3 & 59 & 62.90 & 84.54  & 93.12  & 238.47 & 27 \\
0.5 & 46 & 40.09 & 99.74  & 127.98 & 423.20 & 30 \\
0.7 & 55 & 51.41 & 94.89  & 112.82 & 170.37 & 8  \\
0.9 & 38 & 37.62 & 106.14 & 143.20 & 429.66 & 8  \\
\hline
\end{tabular}
\end{table}

\medskip
\noindent Among the tested values, $\rho=0.9$ produced the lowest
capacity-exceedance frequency and cumulative excess, the highest useful DR,
and only eight unnecessary offers. This improvement was accompanied by the
highest incentive expenditure, whereas $\rho=0.7$ produced the lowest raw
dissatisfaction and the same number of unnecessary offers. Thus,
$\rho=0.9$ was retained for its stronger capacity-related performance, while
the sensitivity results indicate the associated economic trade-off. The
analysis was conducted using a single training seed; the selected
$\rho=0.9$ configuration was subsequently evaluated across three independent
runs in the main analysis.

\FloatBarrier
\section{Household-level representative-day profiles}
\label{app:household_profiles}

\begin{figure}[H]
    \centering
    \includegraphics[width=0.66\textwidth]
    {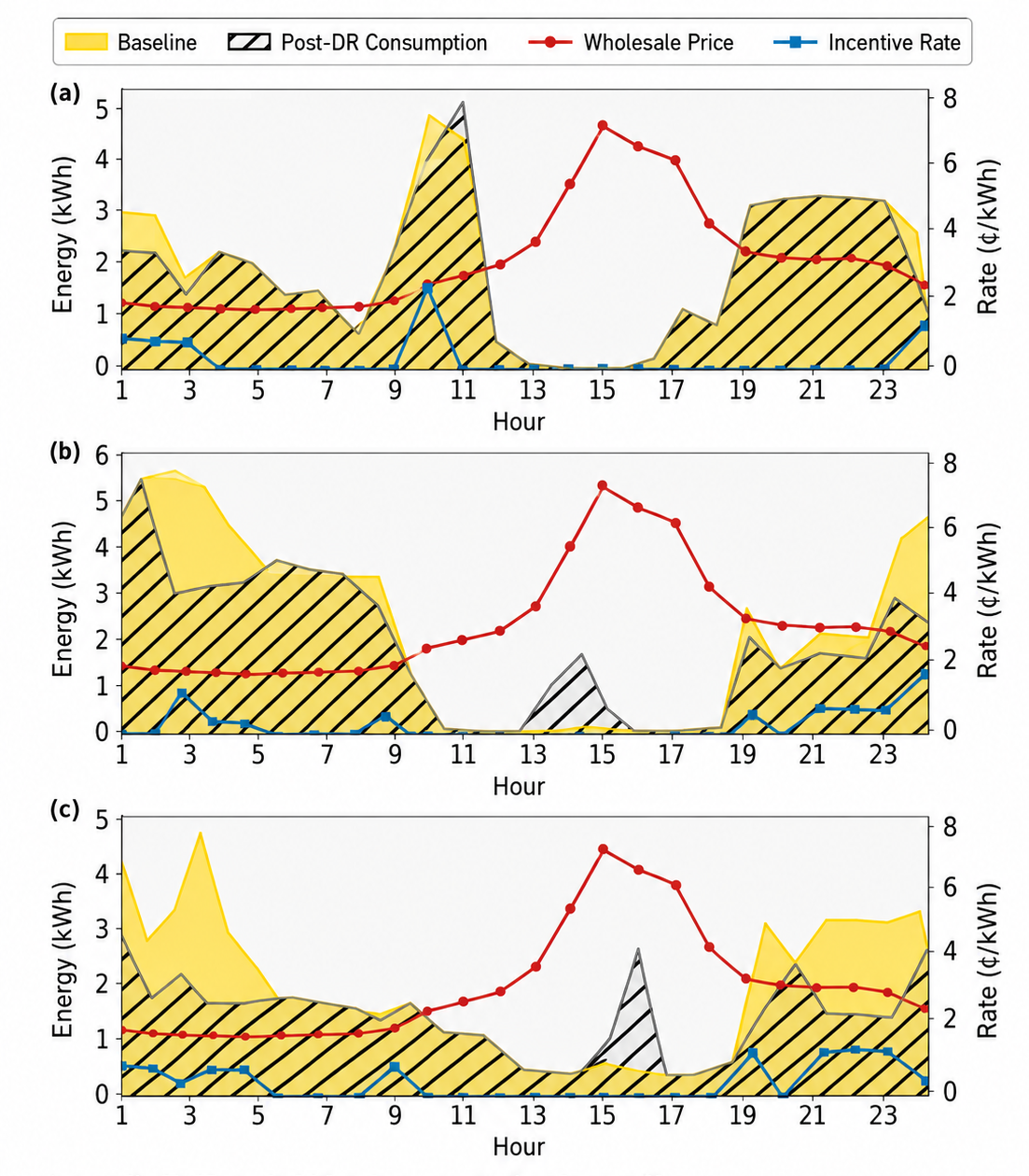}
    \caption{Household-level wholesale price, incentive rate, and consumption
    profiles for the three EUs on 27 July 2018 (Seed 0).}
    \label{fig:household_energy_profiles_day208}
\end{figure}

\noindent Fig.~\ref{fig:household_energy_profiles_day208} shows the
household-level baseline and post-DR consumption, wholesale price, and
household-specific incentive rates for 27 July 2018 (Seed 0), complementing
the appliance-level results in Fig.~\ref{fig:device_schedule_day208}.

\FloatBarrier

\section*{Data and code availability}

\noindent The code, configurations, selected trained checkpoints, and consolidated results
used in this study are available at
\url{https://github.com/ShafaghAPashaki/CADR-Residential-Incentive-Based-Demand-Response}.
Residential load data from Pecan Street Dataport are not redistributed and
must be obtained separately under the provider's access terms. The ERCOT
wholesale-price data were obtained through EnergyOnline.

\bibliographystyle{elsarticle-num}
\bibliography{References}

\end{document}